\documentclass[aps,pra,reprint,groupedaddress]{revtex4-2}
\usepackage{graphicx}

\usepackage[colorlinks=true,
            linkcolor=blue,
            citecolor=blue,
            urlcolor=blue]{hyperref}

\usepackage{amsmath}
\usepackage{mathrsfs}
\usepackage{amsfonts}
\usepackage{dsfont}
\usepackage{xcolor}
\usepackage{braket}
\usepackage{relsize}
\usepackage{overpic}

\usepackage[colorinlistoftodos]{todonotes}
\usepackage{soul}
\newcommand{\ie}{\emph{i.e.}}

\newcommand{\cf}{\emph{cf.}}

\newcommand{\one}{\mathds 1}

\mathchardef\ordinarycolon\mathcode`\:
\mathcode`\:=\string"8000
\begingroup \catcode`\:=\active
  \gdef:{\mathrel{\mathop\ordinarycolon}}
\endgroup
\DeclareMathOperator{\Ran}{Ran}

\begin{document} 

% Use the \preprint command to place your local institutional report
% number in the upper righthand corner of the title page in preprint mode.
% Multiple \preprint commands are allowed.
% Use the 'preprintnumbers' class option to override journal defaults
% to display numbers if necessary
%\preprint{}

%Title of paper
\title{The Lifted Berry Phase for Paths of Density Matrices}

% repeat the \author .. \affiliation  etc. as needed
% \email, \thanks, \homepage, \altaffiliation all apply to the current
% author. Explanatory text should go in the []'s, actual e-mail
% address or url should go in the {}'s for \email and \homepage.
% Please use the appropriate macro foreach each type of information

% \affiliation command applies to all authors since the last
% \affiliation command. The \affiliation command should follow the
% other information
% \affiliation can be followed by \email, \homepage, \thanks as well.
\author{J. Gómez}
\email{jd.calderon@uniandes.edu.co}
%\homepage[]{Your web page}
%\thanks{}
\altaffiliation{Pontificia Universidad Cat\'olica de Chile, Santiago, Chile}
\affiliation{Universidad de los Andes, Cra 1\#18A - 12, 111711 Bogot\'a, Colombia}

\author{A.F. Reyes-Lega}
\email[]{anreyes@uniandes.edu.co}
%\homepage[]{Your web page}
%\thanks{}
%\altaffiliation{}
\affiliation{Universidad de los Andes, Cra 1\#18A - 12, 111711 Bogot\'a, Colombia}

\author{L. Sequera}
\email[]{la.sequera@uniandes.edu.co}
%\homepage[]{Your web page}
%\thanks{}
%\altaffiliation{}
\affiliation{Universidad de los Andes, Cra 1\#18A - 12, 111711 Bogot\'a, Colombia}

\author{S. Tabban}
\email[]{sm.tabban@uniandes.edu.co}
%\homepage[]{Your web page}
%\thanks{}
%\altaffiliation{}
\affiliation{Universidad de los Andes, Cra 1\#18A - 12, 111711 Bogot\'a, Colombia}

%Collaboration name if desired (requires use of superscriptaddress
%option in \documentclass). \noaffiliation is required (may also be
%used with the \author command).
%\collaboration can be followed by \email, \homepage, \thanks as well.
%\collaboration{}
%\noaffiliation

\date{\today}

\begin{abstract}
Geometric phases, epitomized by the Berry phase and central to topological quantum matter, play a fundamental role in quantum physics. While the geometric structure of pure-state evolution is well understood, its extension to mixed states—relevant at finite temperature and in open systems—remains unsettled. We introduce the lifted Berry phase, a geometric phase associated with closed paths of density matrices. Given such  a path, we construct a corresponding family of projections acting on an enlarged Hilbert space and define the Berry connection induced by these projections. The holonomy of this connection defines the lifted Berry phase. We show that it coincides with the Uhlmann phase in simple situations, such as a spin-$1/2$
 in a magnetic field, but differs in general, reflecting its origin in a distinct geometric connection. In contrast to the Uhlmann construction, mixed-state paths can be continuously deformed to pure-state paths within the same geometric framework, ensuring a well-defined 
zero-temperature limit of the lifted projections. For a smooth loop of Hamiltonians with a nondegenerate, gapped ground state, the holonomy of the limiting lifted path contains the ground-state Berry factor as one of its eigenvalues. Our construction establishes a unified geometric framework for pure and mixed states, thereby placing mixed-state geometric phases on the same conceptual footing as the Berry phase.
\end{abstract}

% insert suggested keywords - APS authors don't need to do this
%\keywords{}
 
%\maketitle must follow title, authors, abstract, and keywords
\maketitle

\section{Introduction}
\noindent 
The study of geometric phases has had an ongoing impact on our understanding of quantum phenomena~\cite{Bohm2003,Cohen2019}. Berry's seminal paper~\cite{Berry1984} showed that adiabatic quantum evolution leads to phase factors of geometric nature. Shortly afterwards,
%~\footnote{Explain dates (cf. The quantum phase, 5 years after...\cite{Berry2008})}
 Simon provided an interpretation of Berry's result in terms of the \emph{holonomy} of a connection on a vector bundle~\cite{Simon1983}. It was soon recognized~\cite{Kohmoto1985} that the curvature of this \emph{Berry connection} also appeared in the formula for the transverse conductivity in the integer quantum Hall effect (QHE), so that the TKNN integers~\cite{Thouless1982} could be interpreted as Chern numbers.  Nowadays, the QHE is considered as one among many quantum systems displaying topological properties. In the field of topological insulators, topological invariants play a prominent role~\cite{Hasan2010a}. There is by now a well-understood classification of symmetry-protected states for fermionic systems in the one particle approximation. According to the dimension and symmetry type, there is an associated topological invariant, giving rise to a \emph{periodic table of topological insulators and superconductors}~\cite{Altland1997,Kitaev2009,Ryu2010, Stone2010, Hasan2010a,Qi2011,Abramovici2012,Thiang2016}.
Beyond the tenfold classification of topological insulators and superconductors, more recent frameworks incorporate additional symmetries, such as crystalline symmetries~\cite{Cornfeld2021}, and address generalized bulk-boundary correspondences, as in higher-order topological phases~\cite{Luo2025}.

While the classification of non-interacting, closed quantum systems is by now well understood, the inclusion of finite temperature, dissipation, or interactions remains a challenging and largely open problem. In such settings, the standard topological invariants---typically defined for ground states or band structures---are no longer directly applicable. Although various approaches have been proposed, such as the Uhlmann phase for mixed states~\cite{Viyuela2014} or non-Hermitian topological indices for open systems~\cite{Kawabata2019}, a unified and robust classification framework is still lacking. The formulation of \emph{meaningful} topological invariants in these more general contexts therefore remains in its early stages.

This may help explain why generalizations of the geometric phase to mixed states have only recently become a focus of attention, despite the fact that the relevant mathematical tools have been available for several decades~\cite{Uhlmann1986,Dabrowski1989,Dabrowski1990}.
The Uhlmann phase has been used to study temperature effects in fermionic lattice systems~\cite{Viyuela2014,Andersson2016,Bhattacharya2018}, spin systems~\cite{Dabrowski1990,Hou2021,NietoGuadarrama2024} and  Bose-Einstein condensates~\cite{Wang2024}, among others. In this context, two issues merit particular attention: (i) the behavior of the limit $T\!\to\! 0$ and whether it reproduces the Berry phase results for ground states, and (ii) the appropriateness of the Uhlmann phase as a candidate for a topological order parameter.

Experimental developments have also made it possible to probe the matrix-valued geometric structures underlying quantum evolution. Wilson-line measurements have been used to reconstruct Bloch states~\cite{Li2016}, and the Wilczek–Zee holonomy has been characterized in an ultracold atomic system using quantum process tomography~\cite{Sugawa2021}. 

Motivated by these questions, in this paper we present an alternative approach to the geometric phase for (closed) paths of density matrices. Given a path of density matrices $\rho(t)$, we construct a path of projections $P_{\rho}(t)$ acting on an \emph{enlarged} Hilbert space and an associated Berry connection. We compute the holonomy of this Berry connection for different examples and find that, while it coincides with the Uhlmann phase in simple cases like that of a spin $1/2$ coupled to a magnetic field, this is not generally the case. 
In contrast to the Uhlmann construction (for which the standard fibre bundle structure is defined over the space of faithful density matrices), in our case paths of mixed states can be continuously deformed to paths of pure states, with the corresponding holonomies being obtained from the same geometric structure. This ensures, in particular, a well-defined zero-temperature limit of the lifted projections. Furthermore, we show that, for a smooth loop of Hamiltonians with a nondegenerate ground state separated from the rest of the spectrum by a gap, the holonomy of the limiting path of lifted projections contains the usual Berry factor associated with the ground state as one of its eigenvalues.

The rest of the paper is organized as follows. In Sec.~\ref{sec:geom-phases} we review Kato’s formulation of adiabatic transport, which leads to a formulation of  the Berry holonomy directly in terms of a path of projectors. This observation motivates the construction in Sec.~\ref{Section: Lifted Berry Phase}, where we associate a path of projectors on an enlarged Hilbert space with each path of density matrices and derive the corresponding lifted Berry connection. We then compare the holonomy of this connection with Uhlmann’s for spins $j=1/2$ and $j=1$ in a rotating magnetic field. In Sec.~\ref{sec:conclusions} we present our conclusions.

\section{Geometric Phases and Projectors}
\label{sec:geom-phases}
\subsection{The adiabatic theorem and Kato's transport equation}\label{Subsection: Adiabatic theorem}
Quite generally, geometric phases arise whenever we have a (differentiable) family of Hamiltonians defined on a parameter manifold. In this sense, there is no \emph{a priori} relation to the adiabatic theorem. The spectral decomposition of the Hamiltonian at each point of the parameter space determines linear subspaces of the Hilbert space which, under suitable gap assumptions, lead to a well-defined structure of vector bundle on the parameter manifold, along with a naturally defined notion of parallel transport (Berry connection). 
Nevertheless, due to the close connection between the operator theory language used in Kato's proof of the adiabatic theorem  and the approach we follow in the present work, we will briefly review 
that theorem in this section. Of particular interest for us will be Kato's \emph{transport equation} (\cf \eqref{eq:Kato-Parallel-transport}).
In the context of the standard formulation of the adiabatic theorem, we begin with a 1-parameter family of Hamiltonians, $H(s)$, where $s$ is a dimensionless parameter, $0\leq s \leq 1$. In order to have control over the rate at which $H(s)$ is changing, a (fixed) time parameter $T$ is introduced. With the time-dependent Hamiltonian $H(t/T)$ we can arrange things so that, in the limit of large $T$, the time evolution of the Hamiltonian is as slow as desired. Schrödinger's equation, for this system, reads
\begin{equation}
i\hbar \frac{d}{dt}|\psi(t)\rangle = H(t/T)|\psi(t)\rangle, \quad 0\leq t\leq T.
\end{equation}
Let $\tilde U_T(t)$ denote the corresponding time-evolution operator, \ie, $|\psi(t)\rangle = \tilde U_T(t) |\psi(0)\rangle$. 
Introducing a new family of unitary operators through $U_T(s):= \tilde U_T(sT)$, we can write Schrödinger's equation in the following form:
\begin{equation}\label{eq:Schrodinger}
 \frac{d}{ds} U_T(s) = -\frac{i}{\hbar} T H(s)U_T(s),\quad 0\leq s\leq 1.
\end{equation}

Let us now suppose that there is a  function $s\mapsto \epsilon (s)$ such that, for each $s\in [0,1]$,
$\epsilon(s)$ is an isolated point in the spectrum of $H(s)$,
separated by a finite gap from the rest of the spectrum, for all $s$.
 Let $P(s)$ be the operator that projects onto the eigenspace
corresponding to $\epsilon(s)$. The adiabatic theorem states that 
\begin{equation}
\label{eq:adiabatic-thm}
\lim_{T\to \infty}(\one -P(s))U_T(s) P(0)=0.
\end{equation} 
Therefore, when the Hamiltonian varies sufficiently slowly, a system initially prepared in an eigenstate of $H(0)$ will remain, at each instant, in the corresponding instantaneous eigenspace of $H(t/T)$. For finite $T$, the statement holds to order $\mathcal O(1/T)$, being  exact only in the limit $T\to \infty$. However, the proof of the theorem involves the construction of a new dynamics, $W(s)$, for which \eqref{eq:adiabatic-thm} is \emph{exact}:
\begin{equation}
\label{eq:W-exact}
(\one -P(s))W(s) P(0)=0.
\end{equation} 
The dynamics determined by the family of unitary operators $\lbrace W(s)\rbrace_{0\leq s\leq 1}$ is called \emph{adiabatic (or Kato) dynamics.}
Physically, it describes an idealized infinitely slow time-evolution, transporting states within the instantaneous eigenspaces without inducing transitions between distinct spectral subspaces.
This adiabatic evolution satisfies a first-order differential equation entirely determined by the family of projectors $P(s)$. Following  \cite{Kato1950,Simon2019},
$W(s)$  is 
defined as the solution of 
\begin{equation}\label{eq:Kato-Parallel-transport}
\frac{d}{ds} W(s) = [\dot P(s), P(s)]\, W(s), \quad W(0) = \one.
\end{equation}
We will call it \emph{Kato's transport equation.} 
More formally, the theorem provides a comparison between two unitary evolutions of the system: the \emph{dynamical evolution}, which solves Schrödinger's equation \eqref{eq:Schrodinger}, and an \emph{adiabatic evolution} $W$ constructed from the instantaneous eigenspaces of $H(t/T)$.

The adiabatic evolution operator $W(s)$ is a unitary operator that maps the instantaneous eigenspaces along the path. Indeed, if $W(s)$ satisfies (\ref{eq:Kato-Parallel-transport}) (including  the initial condition $W(0) = \one$), then it is necessarily unitary and also satisfies the following identity~\cite{Kato1950,Simon2019}:
\begin{equation}\label{eq:cond Kato}
  P(s)  =W(s) P(0) W(s)^\dagger , \quad s \in [0,1].
\end{equation}
Under suitable regularity assumptions, the proof proceeds by establishing the following estimate,
\begin{equation}
\label{eq:Simon-17.25}
\left\| U_T(s)P(0) -e^{-i \frac{T}{\hbar}\int_0^s\epsilon(u)du} W(s)P(0)\right\|=\mathcal{O}(1/T),
\end{equation}
which is then used to obtain the desired result, Eq. (\ref{eq:adiabatic-thm}).
The meaning of  (\ref{eq:adiabatic-thm}) is that, in the limit $T\to \infty$, $U_T(s)$ maps  $\mathrm{ran}\,P(0)$ to  $\mathrm{ran}\,P(s)$. In contrast, (\ref{eq:Simon-17.25}) not only \emph{implies} (\ref{eq:adiabatic-thm}), but also tells us that---up to a phase---the limiting dynamics is precisely $W(s)$, which is the unique solution to the transport equation (\ref{eq:Kato-Parallel-transport}).   
But, as we will make explicit in the next sections, this transport equation has a deep geometrical meaning. It describes the parallel transport associated to a connection which is naturally defined by the family of projection maps $\lbrace P(s) \rbrace_{0\leq s\leq 1}$. If the family of Hamiltonians forms a closed loop, so that $H(1)=H(0)$, then (\ref{eq:Simon-17.25}) expresses the fact that the limiting (adiabatic) evolution leads to a phase change which is not what one would naively expect, namely, the dynamic phase $\exp{(-\frac{i}{\hbar}\int_0^T\epsilon(\tau/T)d\tau)}$. There will be an additional factor, given by $W(1)$. As we will illustrate in the next section, the Berry phase associated to the chosen eigenstate belongs to the spectrum of this operator. In the more general case of a  degenerate energy level, $W(1)$ is still a unitary map acting on $\mathrm{ran}\,P(0)$. Geometrically, it is a holonomy operator, and gives precisely the Wilczek-Zee holonomy~\cite{Wilczek1984}.

It will be convenient to define 
\begin{equation}
%\label{}
  \widehat{W}(s) := W (s)\,P(0).
\end{equation}
From equations \eqref{eq:Kato-Parallel-transport} and \eqref{eq:cond Kato}, one readily obtains
\begin{equation}\label{eq:P.T reduced}
\frac{d}{ds}\, \widehat{W}(s) = [\dot{P}(s), P(s)]\, \widehat{W}(s), \quad \widehat{W}(0)=P(0).
\end{equation}
This last equation can be regarded as Kato's transport equation \emph{restricted} to the evolving subspace $\mathrm{ran}\,P(s)$. In contrast with $W(s)$, which is unitary on the whole Hilbert space, $\widehat{W}(s)$ is only a \emph{partial isometry}, satisfying
\begin{equation}
\widehat{W}(s)^\dagger \widehat{W}(s) = P(0),
\quad
\widehat{W}(s)\widehat{W}(s)^\dagger = P(s).
\end{equation}
Hence, $\widehat{W}(s)$ implements an isometric identification between the instantaneous subspaces $\mathrm{ran}\,P(0)$ and $\mathrm{ran}\,P(s)$.
\subsection{Berry phase in terms of projectors}\label{Subsection: BerryPhase}
Our aim in this section is to highlight the relation between the Berry phase and Kato's transport equation \eqref{eq:Kato-Parallel-transport}, thus preparing the ground for the definition of a new geometric phase. 
 Let $M$ be a parameter manifold and $R: [0,T]\rightarrow  M$ a closed path in $M$, \ie, $R(T)=R(0)$. For each fixed value of $t\in [0,T]$, we may consider the spectral decomposition  of $H(R(t))$. We first consider the simplest case, where the Hamiltonian has a discrete, non-degenerate spectrum $\lbrace E_n(t)\rbrace_n$. Let $|n,t\rangle$ denote a choice of normalized eigenvector of $H(R(t))$, corresponding to the energy eigenvalue $E_n(t)$. Whereas the eigenvector $|n,t\rangle$ is  defined only up to a $U(1)$ phase, the projector $P_n(t):=|n,t\rangle \langle n,t |$ is uniquely defined.
 According to the adiabatic theorem, a sufficiently slow variation of the time-dependent Hamiltonian  $H(R(t))$ ensures that if the system is initially in a state $|\psi(0)\rangle$ that is an eigenstate  of $H(R(0))$, then at any later time $t$ the state  $|\psi(t)\rangle$ remains an eigenstate of $H(R(t))$.
Thus, if the initial state is the $n$th eigenstate of $H(R(0))$, $|\psi(0)\rangle= |n,0\rangle$, then the state at time $t$ will 
be of the form 
\begin{equation}
|\psi(t)\rangle = \exp \left ( i\gamma_n(t)-i\int_0^t E_n(\tau) d\tau/\hbar \right ) |n,t \rangle.
\end{equation}  
Demanding that $|\psi(t)\rangle$ be a solution to Schr\"odinger's equation, one obtains the well-known expression~\cite{Berry1984}
\begin{equation}
\label{eq:Berry-phase84}
\gamma_n(t)= i\int_0^t\langle n,\tau|\frac{d}{d\tau}|n, \tau\rangle  d\tau.
\end{equation}
If the path $R(t)$ forms a closed loop $C$, then $\gamma_n(C) \equiv \gamma_n(T)$ is the celebrated Berry phase. In terms of the adiabatic evolution, $\exp(i\gamma_n(C))$  corresponds \emph{exactly} to the action of $\widehat{W}(1)$ on the initial eigenspace, where $\widehat{W}(s)$ is the unique solution of \eqref{eq:P.T reduced}. 

We now justify the last statement through an explicit example, that of a spin-$1/2$ coupled to a unit magnetic field. The Hamiltonian is given by 
\begin{equation}
H(\hat R)= \vec \sigma \cdot {\hat R}, 
\end{equation}
with
\begin{equation}
  \hat R= (\sin\theta \cos\varphi,\sin\theta \sin\varphi,\cos\theta).
\end{equation}
The eigenvectors of $H(\hat R)$ are given by
\begin{eqnarray}
\left|\psi_{+}\right\rangle &=&\cos \frac{\theta}{2}|+\rangle+e^{i \varphi} \sin \frac{\theta}{2}|-\rangle, \\
\left|\psi_{-}\right\rangle&=&-\sin \frac{\theta}{2} e^{-i \varphi}|+\rangle+\cos \frac{\theta}{2}|-\rangle.
\end{eqnarray}
For a closed loop at fixed $\theta$ with $0\leq \varphi <2\pi$ we have
\begin{equation}
\langle  \psi_{\pm}|\partial_\varphi| \psi_{\pm}\rangle =\pm i\sin^2\frac{\theta}{2}.
\end{equation}
Integrating over $\varphi$ according to \eqref{eq:Berry-phase84}, we obtain the two possible Berry phases for this example,  
%$e^{i\gamma_{\pm}}$, where 
\begin{equation}
\label{eq:gamma_pm}
 \lbrace e^{i\gamma_{+}},\,  e^{i\gamma_{-}}\rbrace,\quad\mbox{where}\quad \gamma_{\pm}=\pi (1\pm\cos\theta).
\end{equation}
Let us now turn to the solution of Kato's transport equation \eqref{eq:Kato-Parallel-transport}. We note that in this 2-level example, the projectors $P_\pm = |\psi_\pm\rangle \langle \psi_\pm|$ satisfy $P_+ + P_-=\one$, from which the identity 
\begin{equation}
%\label
  [\dot P_+,P_+] = [\dot P_-,P_-]
\end{equation}
is obtained. Therefore, we need only consider $P_+$, which is given by 
\begin{equation}
P_+=\frac{1}{2}\left(\begin{array}{cc}
1+\cos \theta & e^{-i \varphi} \sin \theta \\
e^{i \varphi} \sin \theta & 1-\cos \theta
\end{array}\right).
\end{equation}  
From this expression we obtain the explicit form of the  commutator $[\dot{P}_{+}, P_{+}]$: 
\begin{equation}
[\dot{P}_{+}, P_{+}]=\frac{i}{2} \sin \theta\left(\begin{array}{cc}
-\sin \theta & e^{-i \varphi} \cos \theta \\
e^{i \varphi} \cos \theta & \sin \theta
\end{array}\right).
\end{equation}
The formal solution to the transport equation is given by a path-ordered exponential. However, in this case it is possible to solve the equation explicitly. In a first step, we diagonalize $[\dot{P}_{+}, P_{+}]$, expressing it in the form
\begin{equation}
[\dot{P}_{+}, P_{+}]=V D_1 V^\dagger, 
\end{equation}
 where
 \begin{equation}
V=\frac{1}{\sqrt{2 (1+\sin\theta)}} 
   \left(\begin{array}{cc}
      \cos \theta             &    (1+\sin \theta) \\
e^{i \varphi} (1+\sin \theta) &    -e^{i \varphi}\cos \theta
         \end{array}
   \right)
\end{equation}
and where $D_1$ is the diagonal matrix
 \begin{equation}
D_1=\frac{i}{2} \sin \theta 
   \left(\begin{array}{cc}
            1     &   0    \\
            0     &   -1
         \end{array}
   \right).
\end{equation}
With this transformation, the transport equation \eqref{eq:Kato-Parallel-transport} takes the form $\dot W = V D_1 V^\dagger W$, where the  ``dot'' denotes derivative with respect to the parameter $\varphi$. If we now define $U:= V^\dagger W$, then the transport equation takes the following form,
\begin{equation}
\dot U = (D_1 + \dot V^\dagger V) U,
\end{equation}
with initial condition $U(0)= V^\dagger(0)$. The advantage of this form of the equation with respect to \eqref{eq:Kato-Parallel-transport} lies in the fact that, whereas $[\dot{P}_{+}, P_{+}]$ depends on $\varphi$, the matrix $D_1 + \dot V^\dagger V$ does not. Hence, the solution of the differential equation amounts to diagonalizing $D_1 + \dot V^\dagger V$.   A direct computation gives
\begin{equation}
D_1 + \dot V^\dagger V = \frac{i}{2}  
   \left(\begin{array}{cc}
            -1     &   \cos \theta    \\
            \cos\theta     &   -1
         \end{array}
   \right)= K D_2 K^\dagger,
\end{equation}
where 
\begin{equation}
%\label{x}
  K= \frac{1}{\sqrt{2}}  
   \left(\begin{array}{cc}
            1     &   1    \\
            1     &   -1
         \end{array}
   \right)\;\;
    \mbox{and}\;\;
   D_2= \frac{1}{2\pi i}  
   \left(\begin{array}{cc}
            \gamma_-     &   0    \\
            0     &   \gamma+
         \end{array}
   \right).
\end{equation}
The explicit solution of the transport equation for $W$ as a function of $\varphi$ is, therefore, given by 
\begin{equation}
  W(\varphi) = V(\varphi)\, K \,e^{\varphi D_2} \,K \,V(0)^\dagger.
\end{equation}
Upon closing the loop ($\varphi = 2\pi$), we have $V(2\pi) = V(0)$. It then follows that the spectrum of $W(2\pi)$ is given by the two phases $\exp(-i \gamma_\pm)$, thus recovering the two Berry phases \eqref{eq:gamma_pm}. Notice that we also have
\begin{equation}
%\label{z}
\widehat{W}_\pm(2\pi) = e^{i\gamma_\pm} P_\pm(0).
  \end{equation}

We now turn to the degenerate case. For simplicity, we work on a finite-dimensional Hilbert space $\mathcal H=\mathbb C^N$. Let us assume that the time-dependent Hamiltonian $H(t)$, $0\leq t \leq 1$, forms a closed loop in such a way that at each time $t$ there is a degeneracy space $V(t)\leq \mathcal H$ of (fixed) dimension $k<N$.
Let $P(t): \mathcal H \rightarrow V(t)$ denote 
 the corresponding rank-$k$ orthogonal projection.
 Now, pick an orthonormal basis $\lbrace | m;0\rangle\rbrace_{m=1}^k$ for $V(0)\equiv \Ran P(0)$. Let $W(t)$ be the solution of the transport equation \eqref{eq:Kato-Parallel-transport} associated with $P(t)$ and define the following ``moving frame'':
 \begin{equation}
 \label{zz}
   |m;t\rangle:= W(t) |m;0\rangle,\quad m=1,\ldots,k.
 \end{equation} 
Clearly, the set $\lbrace | m;t\rangle\rbrace_{m=1}^k$ is an orthonormal basis for $V(t)$.
Differentiating with respect to $t$ and using the defining properties of $W(t)$, one finds that these vectors satisfy
\begin{equation}
\label{eq:dt-frame}
\langle m;t | \tfrac{d}{dt} | n;t\rangle \; = \; 0, \qquad m,n = 1, \ldots, k.
\end{equation}
In fact, from $P^2=P$ one obtains $P\dot P P=0$. This identity---together with 
\eqref{eq:Kato-Parallel-transport} and \eqref{eq:cond Kato}---implies \eqref{eq:dt-frame}.

The above relation motivates the following definition: we say that a family of orthonormal eigenvectors 
$\{\ket{\psi_n(t)}\}_{n = 1}^k$ spanning $V(t)$ is \emph{parallel transported} along the path if it satisfies
\begin{equation}\label{eq:P.T condition}
\langle \psi_m(t) | \tfrac{d}{dt} | \psi_n(t)\rangle = 0,
\qquad m,n = 1,\ldots,k.
\end{equation}
Now, if a family of orthonormal vectors $\{\ket{\psi_n(t)}\}_{n=1}^k$ satisfies the parallel transport condition~\eqref{eq:P.T condition}, we can associate to it a partial isometry $\widehat{W}_\psi(t)$ mapping the initial eigenspace $V(0)$ onto $V(t)$, defined by
\[
\widehat{W}_\psi(t)\,\ket{\psi_n(0)} := \ket{\psi_n(t)}, 
\qquad n = 1,\ldots,k.
\]
A straightforward computation using the parallel trans\-port condition~\eqref{eq:P.T condition} shows that
\[
[\dot{P}(t),P(t)]\,\ket{\psi_n(t)} 
= \ket{\dot{\psi}_n(t)}.
\]
Consequently,
\begin{align*}
[\dot P(t),P(t)]\,\widehat{W}_\psi(t)\ket{\psi_n(0)}
&= [\dot P(t),P (t)]\,\ket{\psi_n(t)}\\
&= \tfrac{d}{dt}\widehat{W}_\psi(t)\ket{\psi_n(0)}.
\end{align*}
Hence, the operator $\widehat{W}_\psi(t)$ satisfies the \emph{reduced} form~\eqref{eq:P.T reduced} of Kato's transport equation. This formulation provides an interpretation of Kato's transport equation as a parallel
transport within the subbundle of instantaneous eigenspaces. We now make this notion explicit by constructing the corresponding \emph{non-Abelian connection one-form}.

Suppose we have a smooth family of orthonormal vectors 
$\{\ket{\phi_n(R(t))}\}_{n=1}^k$ forming a basis for the eigenspace 
$V(R(t))$ along a path $R(t)$ in parameter space.  
Locally---that is, within a smooth trivialization of the bundle---one can find a path of unitary matrices $U(R(t))\in\mathrm{U}(k)$ such that the transformed frame
\begin{equation}\label{eq:newFrame Berry}
\ket{\psi_n(R(t))} = \sum_{m=1}^k \ket{\phi_m(R(t))}\,U_{mn}(R(t))
\end{equation}
satisfies the parallel transport condition~\eqref{eq:P.T condition}.
This requirement determines the evolution of $U(R(t))$. Differentiating the expression for $\ket{\psi_n(R(t))}$~\eqref{eq:newFrame Berry} and using the orthonormality of the $\{\ket{\phi_n(R(t))}\}_n$, one finds that $U(R(t))$ must satisfy the first-order differential equation
\begin{equation}\label{eq:differential equation Berry 1 form}
\frac{dU(t)}{dt} = -\,\mathcal{A}_B(R(t))\,U(t), 
\qquad U(0) = \one,
\end{equation}
where the matrix $\mathcal{A}_B(R(t))$ has entries
\begin{equation}\label{eq:Berry 1-form}
(\mathcal{A}_B)_{mn}(R(t)) 
= \langle \phi_m(R(t)) | \tfrac{d}{dt} | \phi_n(R(t))\rangle.
\end{equation}
The matrix $\mathcal{A}_B(R(t))$ thus defines the \emph{non-Abelian connection one-form} associated with the path of projectors $P(R(t))$. In this language, the matrix $U(t)$ represents the parallel transport operator in the moving frame $\{\ket{\phi_n(R(t))}\}$, and its solution is expressed as the path-ordered exponential
\begin{equation}\label{eq: path ordered}
U(t) = \mathcal{P}\exp\!\left(-\int_0^t \mathcal{A}_B(R(\tau))\, d\tau \right).
\end{equation}
For a detailed exposition of non-Abelian phases, the reader is referred to \cite[\S 5]{Bohm2003}.

It is worth emphasizing that the geometric phase has an intrinsic geometric meaning, independent of the adiabatic theorem. As is well-known, it can be defined purely in terms of the geometry induced by the family of spectral projections associated to a parameter-dependent Hamiltonian. Here, inspired by the seminal work of Corach, Porta and Recht~\cite{Corach1990}, we describe the canonical connection on the homogeneous principal bundle associated with orthogonal projections of fixed rank and establish its relation to Kato's transport equation. This reformulation of the geometric structures underlying the Berry phase is at the basis of our proposal of parallel transport for paths of density matrices. For simplicity, we present the construction of the bundle in the finite dimensional context, but remark that it can be easily generalized to the infinite dimensional setting.

Let us start by  considering the space $M_N(\mathbb{C})$ of complex $N\times N$ matrices and the \emph{submanifold} of orthogonal projection matrices of fixed rank $k < N$. This space can be naturally identified with the Grassmann manifold $\mathrm{Gr}_k(\mathbb{C}^N)$, whose points correspond to $k$-dimensional subspaces of $\mathbb{C}^N$.
The unitary group $\mathrm{U}(N)$ acts on $\mathrm{Gr}_k(\mathbb{C}^N)$ by conjugation, that is, 
\begin{equation}
U: P \mapsto U P U^\dagger.
\end{equation}
Moreover, the action is \emph{transitive}, meaning that---given two rank-$k$ orthogonal projections $P$ and $Q$---there is a unitary matrix $U$ such that   $Q=U P U^\dagger$. Fixing a reference projection $P_0$, one obtains a principal bundle
with total space $\mathrm{U}(N)$, base manifold $\mathrm{Gr}_k(\mathbb{C}^N)$, and projection map
\begin{equation}
\pi: \mathrm{U}(N) \longrightarrow \mathrm{Gr}_k(\mathbb{C}^N), \qquad 
\pi(g):= g P_0 g^\dagger.
\end{equation}
The structure group of the bundle is the stabilizer of $P_0$, namely the subgroup
\begin{equation}
\mathrm{G} := \{\, g \in \mathrm{U}(N) \mid g P_0 = P_0 g \,\}.
\end{equation}
Adapting to our case the theory developed in~\cite{Corach1990}, we will now describe the construction of a canonical connection on this bundle.  

We start by identifying the vertical space $V_g$ at $g\in \mathrm{U}(N)$. By definition, $V_g$ is the space of tangent vectors
$X\in T_g \mathrm{U}(N)$ such that $(\pi_*)_g(X)=0$, where $(\pi_*)_g$ denotes the tangent map evaluated at the point $g$.  
Since the total space is a Lie group, it is enough to compute $V_e$, 
the vertical space at the identity $e\equiv\one_N$ of $U(N)$. 
 In this case, the tangent space $T_eU(N)$ is just the Lie algebra $\mathfrak u(N)$. Take $X\in\mathfrak u(N)$ and consider the path $U_t=\exp(tX)$. By definition of the tangent map, the condition  $(\pi_*)_{e}(X)=0$ is equivalent to 
\begin{equation}
\left. \frac{d}{dt} U_t P_0 U_t^\dagger\right|_{t=0}  \equiv [X,P_0]= 0.
\end{equation}
This, in turn, is equivalent to the identities
\begin{equation}
P_0 X P_0^\bot =0= P_0^\bot X P_0.
\end{equation}
A short computation using $T_g \mathrm{U}(N) = g \cdot \mathfrak u(N)$ then gives $V_g = g\cdot V_e$.

Having identified the vertical subspaces, we now turn to the construction of a complementary horizontal distribution. Recall that a connection on a principal bundle can be specified by choosing, at each $g\in\mathrm{U}(N)$, a horizontal subspace $H_g\subset T_g\mathrm{U}(N)$ such that
\begin{equation}
T_g\mathrm{U}(N)=V_g\oplus H_g,
\end{equation}
with the additional requirement that this choice be compatible with the right action of the structure group~\cite{Nakahara1990}: 
\begin{equation}
H_{gh}=(R_h)_*H_g,\qquad h\in G.
\end{equation}

As in the characterization of the vertical subspaces, we begin at the identity. For any $X\in T_e\mathrm{U}(N)=\mathfrak{u}(N)$, using $\one_N=P_0+P_0^\perp$, we have
\begin{align}
X &= (P_0 + P_0^\perp) X (P_0 + P_0^\perp)  \nonumber \\
&= \left(P_0 X P_0^\perp + P_0^\perp X P_0\right) + \left(P_0 X P_0 + P_0^\perp X P_0^\perp\right).
\end{align}
The second term clearly  belongs to $V_e$. It is therefore natural to define the complementary subspace
\begin{equation}
H_e := \left\{ X \in \mathfrak{u}(N)\, | \, P_0 X P_0 = 0 = P_0^\perp X P_0^\perp \right\}.
\end{equation}
Thus, $V_e$ and $H_e$ consist, respectively, of the block-diagonal and off-diagonal components of $\mathfrak{u}(N)$ with respect to the decomposition
\begin{equation}
\mathbb{C}^N=\operatorname{Ran}P_0\oplus\operatorname{Ran}P_0^\perp,
\end{equation}
and consequently
\begin{equation}
\mathfrak{u}(N)=V_e\oplus H_e.
\end{equation}

We now extend the horizontal subspace at the identity to arbitrary points of the total space by left translation. Namely, for each $g\in\mathrm{U}(N)$, we define
\begin{equation}
H_g:=g\cdot H_e.
\end{equation}
Since $T_g\mathrm{U}(N)=g\cdot\mathfrak{u}(N)$ and $V_g=g\cdot V_e$, the decomposition $\mathfrak{u}(N)=V_e\oplus H_e$ immediately gives
\begin{equation}
T_g\mathrm{U}(N)=V_g\oplus H_g.
\end{equation}

It remains to verify that this choice is compatible with the right action of the structure group. Let $h\in G$. Since $h$ commutes with $P_0$, conjugation by $h$ preserves the off-diagonal decomposition determined by $P_0$, and hence
\begin{equation}
h^{-1}H_e h = H_e.
\end{equation}
Therefore,
\begin{align*}
(R_h)_* H_g &= (g H_e)h \\
&= gh \left (h^{-1} H_e h \right) \\
&= H_{gh}.
\end{align*}
Thus, the assignment $g \mapsto H_g$  defines a horizontal distribution compatible with the principal right action, and hence a connection on the bundle.

The connection constructed above is precisely the one underlying Kato's parallel transport described in Section~\ref{Subsection: Adiabatic theorem}. More specifically, let $P(t)$ be a smooth path of projections and let $W(t)$ be a lift satisfying
\begin{equation}
P(t)=W(t)P_0W(t)^\dagger.
\end{equation}
Then, Kato's transport equation~\eqref{eq:Kato-Parallel-transport} determines a horizontal lift with respect to the distribution $g \mapsto H_g$ defined above.

\section{The lifted Berry Phase}\label{Section: Lifted Berry Phase}

\subsection{From density matrices to projections}\label{Sub: from density matrices to projections}

We now present the main construction of this work, which provides a geometric framework for paths of density matrices in terms of orthogonal projections. The key idea is to associate with each density matrix an orthogonal projection acting on an enlarged Hilbert space, so that a path of density matrices is mapped to a path of fixed-rank projections. This allows us to apply the geometric framework developed in the previous section and will lead naturally to our definition of the \emph{lifted Berry phase}.

Let $\rho \in M_n(\mathbb{C})$ be a density matrix, so that
\begin{equation}
\rho \geq 0,\qquad \operatorname{Tr}(\rho) = 1.
\end{equation}
In particular, observe that $\one - \rho$ is a positive matrix, and hence both $\rho^{1/2}$ and $(\one - \rho)^{1/2}$ are well defined. We associate with $\rho$ the operator
\begin{equation}\label{eq: projectorDensity}
P_\rho:=
\begin{pmatrix}
\rho & \rho^{1/2}(\one - \rho)^{1/2} \\
\rho^{1/2}(\one - \rho)^{1/2} & \one - \rho
\end{pmatrix}.
\end{equation}
Since $\rho$ and $\one-\rho$ are functions of the same self-adjoint operator, all the entries in Eq.~\eqref{eq: projectorDensity} commute. A direct computation then gives
\begin{equation}
P_\rho^\dagger = P_\rho,
\qquad
P_\rho^2 = P_\rho,
\end{equation}
and therefore $P_\rho \in M_{2n}(\mathbb{C})$ is an orthogonal projection.

To relate these projections to the geometric framework introduced in the previous section, consider the unitary matrix
\begin{equation}\label{eq: unitaryDensity}
U_\rho := \begin{pmatrix}
\rho^{1/2} & (\one - \rho)^{1/2} \\
(\one - \rho)^{1/2} & -\rho^{1/2}
\end{pmatrix}.
\end{equation}
Indeed, if we fix the reference projection
\begin{equation}
P_0:=
\begin{pmatrix}
\one & 0 \\
0 & 0
\end{pmatrix},
\end{equation}
then
\begin{equation}\label{eq: sameOrbit}
P_\rho = U_\rho P_0 U_\rho^\dagger.
\end{equation}
Therefore, $P_\rho$ belongs to the same unitary orbit as $P_0$ under the action of the unitary group in $M_{2n}(\mathbb{C})$. In particular, $P_\rho$ has rank $n$, independently of the rank of the density matrix $\rho$.

A continuous path of density matrices $\rho(t)$ therefore determines, through the assignment $\rho(t) \mapsto P_{\rho(t)}$, a continuous path of rank-$n$ orthogonal projections in the fixed space $\mathbb C^{2n}$. Whenever the lifted path $P_{\rho(t)}$ is piecewise continuously differentiable, we may apply the parallel-transport construction developed in the previous section. In particular, Kato's transport equation defines parallel transport along the associated path of projections and, for a closed path $\rho(t)$, an associated holonomy. We will refer to the resulting holonomy as the \emph{lifted Berry phase}.

An important feature of this construction is that it does not require $\rho$ to be invertible. Indeed, even if the rank of $\rho$ changes along a path, Eq.~\eqref{eq: sameOrbit} guarantees that the corresponding projections $P_\rho$ remain of fixed rank. Thus, both full-rank and rank-deficient density matrices are mapped into the same Grassmannian of rank-$n$ projections. This should be contrasted with the standard principal-bundle formulation of Uhlmann parallel transport, which is naturally defined over the space of faithful (invertible) density matrices. Extending that construction to rank-deficient states requires treating separately the changes in the rank of the density operator. In the present formulation, no such restriction is necessary: a path of full-rank density matrices may approach a rank-deficient, and eventually pure, state while the associated path $P_\rho$ remains within the same fixed-rank manifold of projections.

This observation is particularly relevant when considering the zero-temperature limit of families of Gibbs states. Although the rank of the density matrices may change in this limit, the associated projections defined in Eq.~\eqref{eq: projectorDensity} remain in the same Grassmann manifold. Thus, both the finite-temperature families and their zero-temperature limits can be studied within the same principal bundle and by means of the same connection.

In particular, consider a smooth closed path of Hamiltonians $H(t)$ with a nondegenerate ground state separated from the rest of the spectrum by a gap along the entire path. The corresponding Gibbs states at inverse temperature $\beta = (k_B T)^{-1}$,
$$ \rho_\beta(t) \; = \; \frac{e^{-\beta H(t)}}{\operatorname{Tr}(e^{-\beta H(t)})}, $$
converge, as $\beta \to \infty$, to the orthogonal projections $P_{\mathrm{GS}}(t)$ onto the respective ground state. It then follows from Eq.~\eqref{eq: projectorDensity} that
$$ \lim_{\beta \to \infty} P_{\rho_\beta(t)} \; = \; \begin{pmatrix}
P_{\mathrm{GS}}(t) & 0 \\
0 & P_{\mathrm{GS}}^\perp(t)
\end{pmatrix} \; =: \; P_\infty(t) \; ,
$$
where $P_{\mathrm{GS}}^\perp(t) := \one - P_{\mathrm{GS}}(t)$. Recalling the identification of the parallel transport associated with this connection with Kato's transport equation, we observe that
$$ [\dot{P}_\infty, P_\infty] \; = \; \begin{pmatrix}
[\dot{P}_{\mathrm{GS}},P_{\mathrm{GS}}] & 0 \\
0 & [\dot{P}_{\mathrm{GS}}^\perp,P_{\mathrm{GS}}^\perp]
\end{pmatrix} \; .
$$
The parallel transport along the limiting path of projections therefore decomposes into the Kato parallel transports associated with $P_{\mathrm{GS}}(t)$ and $P_{\mathrm{GS}}^\perp(t)$. In particular, the usual Berry phase associated with the path of ground states is recovered as an eigenvalue of the corresponding holonomy. It is worth emphasizing that this recovery takes place within the very same principal bundle and with the same connection used to describe the geometric phases at finite temperature.

\paragraph*{Remark.---}
The construction above is closely related to the usual notion of purification, although it should not be confused with a vector-state purification of $\rho$. Rather than associating with $\rho$ a pure state on a tensor-product Hilbert space, Eq.~\eqref{eq: projectorDensity} associates with $\rho$ an orthogonal projection on the doubled space $\mathbb{C}^n\oplus\mathbb{C}^n$. This type of construction is closely related to the doubled-space representation of quasifree states originally introduced by Powers and St\o rmer~\cite{Powers1970} (see also Araki~\cite{Araki1971}). In the present work, however, its role is geometric: it converts a path of density matrices into a path of fixed-rank projections, to which the Berry--Kato parallel transport can be applied.

\subsection{Construction of the connection}\label{subsec:Berry}

Having associated a path of density matrices $\rho(t)$ in $M_n(\mathbb{C})$ with a path of orthogonal projections $P_{\rho(t)}$ in $M_{2n}(\mathbb{C})$, we can now make the corresponding parallel transport explicit on the principal bundle introduced in Section~\ref{Subsection: BerryPhase}. As discussed there, the non-Abelian connection one-form $\mathcal{A}_B$, see Eq.~\eqref{eq:Berry 1-form}, can be obtained by choosing a local orthonormal frame for the range of the projection. Our goal in this subsection is therefore to construct such a frame for $\Ran P_{\rho(t)}$ and, from it, derive an explicit expression for $\mathcal{A}_B$ in terms of the spectral data of $\rho(t)$.

Let
\begin{equation}\label{eq:spectral-decomposition-rho}
    \rho(t) = \sum_{j = 1}^{n} \lambda_j(t) \ket{\phi_j(t)} \bra{\phi_j(t)}
\end{equation}
be the spectral decomposition of $\rho(t)$, where $\{\ket{\phi_j(t)}\}_{j=1}^{n}$ is an orthonormal basis and $0 \leq \lambda_j(t) \leq 1$. For simplicity, we will omit the explicit dependence on $t$ whenever no confusion may arise. Using \eqref{eq:spectral-decomposition-rho} and \eqref{eq: projectorDensity}, the projection $P_\rho$ can be written as
\begin{equation}\label{eq:lifted-projector-spectral}
P_\rho   
= \sum_{j = 1}^{n} \begin{pmatrix}
        \lambda_j E_j & \sqrt{\lambda_j(1 - \lambda_j)}\, E_j  \\[2mm]
        \sqrt{\lambda_j(1 - \lambda_j)}\,  E_j & (1 - \lambda_j) E_j
    \end{pmatrix}, 
\end{equation}
where $E_j=\ket{\phi_j} \bra{\phi_j}$.
This expression naturally provides an orthonormal basis for the range of $P_\rho$. Indeed, defining
\begin{equation}\label{eq:lifted-frame}
    \ket{\Psi_j} := \begin{pmatrix}
        \sqrt{\lambda_j}\ket{\phi_j}\\[1mm]
        \sqrt{1 - \lambda_j}\ket{\phi_j}
    \end{pmatrix},
\end{equation}
each term in Eq.~\eqref{eq:lifted-projector-spectral} can be written as $\ket{\Psi_j} \bra{\Psi_j}$, and hence
\begin{equation}
    P_\rho = \sum_{j = 1}^{n} \ket{\Psi_j} \bra{\Psi_j}.
    \label{eq:lifted-projector-frame}
\end{equation}
In particular, observe that $\braket{\Psi_j|\Psi_k} = \delta_{j,k}$. Therefore, $\{\ket{\Psi_j}\}_{j = 1}^{n}$ is an orthonormal basis of $\Ran P_\rho$.

We can now use this basis to construct a local section and evaluate the non-Abelian connection one-form $\mathcal{A}_{\mathrm B}$, whose matrix elements in the frame $\{\ket{\Psi_j}\}_{j = 1}^{n}$ are precisely $\big(\mathcal{A}_{\mathrm B}\big)_{j k} = \braket{\Psi_j|\dot{\Psi}_k},$ where the dot denotes differentiation with respect to the parameter along the path.
A straightforward computation yields
\begin{equation}\label{eq:lifted-Berry-intermediate}
\hspace{-0.5em}    \braket{\Psi_j|\dot{\Psi}_k} = \left[\sqrt{\lambda_j \lambda_k} + \sqrt{(1 - \lambda_j) (1 - \lambda_k)} \,\right]    \braket{\phi_j|\dot{\phi}_k}.
\end{equation}
To write this expression in matrix form, let $V(t)$ denote the unitary matrix whose columns are the vectors $\ket{\phi_j(t)}$, and let $\operatorname{D}(\sqrt{\rho(t)})$ and $\operatorname{D}(\sqrt{\one - \rho(t)})$ denote the diagonal matrices whose entries are, respectively, $\sqrt{\lambda_j(t)}$ and $\sqrt{1 - \lambda_j(t)}$. Since 
$$\left(V^\dagger\dot V\right)_{jk} = \braket{\phi_j|\dot{\phi}_k},$$
the connection one-form $\mathcal{A}_B$ takes the form
\begin{eqnarray}\label{eq:Thermal Berry 1 form}
\lefteqn{  \mathcal{A}_B(t) = \operatorname{D}(\sqrt{\rho(t)}) \, V^\dagger(t) \dot V(t) \, \operatorname{D}(\sqrt{\rho(t)}) { } }\nonumber\\
& & { } + \operatorname{D}(\sqrt{\one - \rho(t)}) \, V^\dagger(t) \dot V(t) \, \operatorname{D}(\sqrt{\one - \rho(t)}). { }
\end{eqnarray}

Equation~\eqref{eq:Thermal Berry 1 form} provides the desired explicit expression for the lifted Berry connection in terms of the spectral data of the density matrix. For a closed path of density matrices, the corresponding holonomy is obtained from the parallel transport generated by $\mathcal{A}_B$. Choosing a periodic orthonormal frame along the path, this holonomy is given by the path-ordered exponential
\begin{equation}   \label{eq:lifted-Berry-holonomy}
    U_{\mathrm B} =  \mathcal{P} \exp\left(-\oint \mathcal{A}_B \right).
\end{equation}
This defines the \textit{lifted Berry holonomy} associated with the closed path $\rho(t)$.

The representation in Eq.~\eqref{eq:Thermal Berry 1 form} is particularly convenient when the path consists of thermal states. In that case, the eigenvectors of the density matrix are those of the underlying Hamiltonian, while the temperature dependence is entirely contained in its eigenvalues. This expression will therefore provide the starting point for the analysis of the zero-temperature limit and for the explicit examples considered below.

\subsection{Examples}\label{Sub: Examples}
We now illustrate our construction making use of the Hamiltonian representing the coupling of a spin-$j$ to an external magnetic field $\mathbf{B}$. Throughout this subsection, we set $\hbar = 1$. By allowing  the magnetic field to point in all directions while keeping a constant magnitude $B$, we can write 
$\mathbf{B}= B\, \mathbf{n}(\theta, \varphi)$, where 
\begin{equation}%\label{}
\mathbf{n}(\theta, \varphi) = (\sin\theta\cos\varphi, \sin\theta\sin\varphi, \cos\theta)
\end{equation}
is a unit vector specifying the magnetic field direction. The Hamiltonian is given by 
\begin{equation}
\label{eq:Hamiltonian-param}
H(\theta,\varphi) = \omega_0 \, \mathbf{n}(\theta,\varphi) \cdot \vec{J},
\end{equation}
where $\omega_0= \gamma B$ is the Larmor frequency and $\gamma$ the gyromagnetic ratio.
We are interested in closed paths corresponding to fixed values of $\theta \in (0,\pi)$, with $\varphi$ varying from $0$ to $2\pi$. These paths correspond to circles of constant latitude on the two-sphere $\mathbb{S}^2$, the parameter space for the Hamiltonian.

\noindent To diagonalize the Hamiltonian, we consider two choices of unitary matrices, depending on whether the spin $j$ is integer or half-integer. For integer spin, we take
\begin{equation}\label{eq: Eigenvectors integer spin}
	V_{\mathrm{int}}(\theta, \varphi) \; := \; e^{-i \varphi J_z} e^{-i\theta J_y} \; ,
\end{equation}
while for half-integer spin, we choose
\begin{equation}\label{eq: Eigenvectors half spin}
	V_{\mathrm{half}}(\theta, \varphi) \; := \; e^{-i\varphi J_z} e^{-i\theta J_y} e^{i\varphi J_z} \; .
\end{equation}
Observe that both choices are periodic in $\varphi$. Denoting either choice by $V_j(\theta,\varphi)$, we can use the commutation relations of $\mathfrak{su}(2)$ to express the Hamiltonian as
\begin{equation}\label{eq: diagonal hamiltonian}
	H(\theta, \varphi) \; = \; \omega_0 V_j(\theta, \varphi) J_z V_j(\theta, \varphi)^\dagger.
\end{equation}
In an orthonormal basis of the spin$-j$ representation in which $J_z$ is diagonal, the columns of the matrix $ V_j(\theta, \varphi)$ correspond to the eigenvectors of $H(\theta, \varphi)$.

 The Gibbs state at inverse temperature $\beta$ is then represented by the density matrix
\begin{equation}\label{eq: density matrix spin-j}
	\rho_\beta(\theta, \varphi) \; = \; \frac{1}{\operatorname{Tr}(e^{-\beta \omega_0 J_z})} V_j(\theta, \varphi)e^{-\beta \omega_0 J_z} V_j(\theta, \varphi)^\dagger \; .
\end{equation}
We now consider the cases $j = 1/2$ and $j = 1$, computing the connection one-form $\mathcal{A}_B(\varphi)$ in Eq.~\eqref{eq:Thermal Berry 1 form} along the paths $\rho_\beta(\theta,\varphi)$ with fixed $\theta$, and determining the spectra of the corresponding holonomy matrices after a full rotation of the magnetic field.
\subsubsection*{Spin $j = 1/2$}
In this case, the angular momentum operators are expressed in terms of the Pauli matrices
$$J_x = \frac{1}{2}\begin{pmatrix}
0 & 1 \\ 1 & 0
\end{pmatrix}, \, J_y = \frac{1}{2}\begin{pmatrix}
0 & -i \\ i & 0
\end{pmatrix}, \, J_z = \frac{1}{2}\begin{pmatrix}
1 & 0 \\ 0 & -1
\end{pmatrix} \, .
$$
The unitary matrix $V_{1/2}(\theta, \varphi)$ defined in Eq.~\eqref{eq: Eigenvectors half spin} then takes the explicit form
\begin{equation*}\label{eq: matrix V spin 1/2}
	V_{1/2}(\theta, \varphi) \; = \; \begin{pmatrix}
	 \cos(\theta/2) & -e^{-i\varphi} \sin(\theta/2) \\
	e^{i\varphi} \sin(\theta/2) & \cos(\theta/2)
\end{pmatrix} \, .
\end{equation*}
The eigenvalues of the corresponding density matrix $\rho_\beta(\theta, \varphi)$ are given by
\begin{equation*}\label{eq: eigenvalues rho spin 1-2}
	\lambda_1  =  \frac{e^{-\beta \omega_0 /2}}{e^{-\beta \omega_0 /2} + e^{\beta \omega_0 /2}}, \;\; \lambda_2  =  \frac{e^{\beta \omega_0 /2}}{e^{-\beta \omega_0 /2} + e^{\beta \omega_0 /2}} \, .
\end{equation*}
To compute the connection one-form $\mathcal{A}_B$, we first observe that the combinations of the eigenvalues appearing in Eq.~\eqref{eq:lifted-Berry-intermediate} satisfy
\begin{equation}\label{eq0: relation eigenvalues spin 1-2}
	\sqrt{\lambda_a \lambda_a} + \sqrt{(1 - \lambda_a)(1 - \lambda_a)} = 1,
\end{equation}
for $a = 1, 2$, while
\begin{equation}\label{eq1: relation eigenvalues spin 1-2}
	\sqrt{\lambda_a \lambda_b} + \sqrt{(1 - \lambda_a)(1 - \lambda_b)} = \operatorname{sech}\left(\frac{\beta \omega_0}{2}\right)
\end{equation}
for $a \neq b$.  Moreover, the explicit expression for $V_{1/2}(\theta,\varphi)$ yields
\begin{equation}\label{eq: V dagger and V differentiated}
	\hspace{-0.5em}V_{1/2}(\theta, \varphi)^\dagger \dot{V}_{1/2}(\theta, \varphi) = \frac{i}{2}\begin{pmatrix}
	1 - \cos\theta & e^{-i \varphi}\sin\theta\\
	e^{i \varphi }\sin\theta & -1 + \cos\theta
\end{pmatrix},
\end{equation}
where the dot denotes differentiation with respect to $\varphi$. Combining Eq.~\eqref{eq0: relation eigenvalues spin 1-2}, Eq.~\eqref{eq1: relation eigenvalues spin 1-2} and Eq.~\eqref{eq: V dagger and V differentiated} into Eq.~\eqref{eq:Thermal Berry 1 form}, we obtain
\begin{equation*}\label{eq: connection A berry spin 1-2}
\mathcal{A}_B  =  \frac{i}{2} \begin{pmatrix}
1 - \cos\theta & \operatorname{sech}\left(\frac{\beta \omega_0}{2} \right) e^{-i \varphi}\sin\theta \\
\operatorname{sech}\left(\frac{\beta \omega_0}{2} \right)e^{i \varphi}\sin\theta & -1 + \cos\theta
\end{pmatrix}.
\end{equation*}
Although the connection one-form $\mathcal{A}_B$ depends explicitly on $\varphi$, the parallel transport equation
$$\frac{d U_B}{d \varphi} \; = \; -\mathcal{A}_B \, U_B, \qquad U_B(\theta, 0) \; = \; \one,$$
can be reduced to a differential equation with constant coefficients. Indeed, introducing the change of variables $U_B(\theta, \varphi) = e^{-i \varphi J_z} \Gamma(\theta, \varphi)$, we obtain
$$\frac{d\Gamma}{d\varphi} \; = \; \left(i J_z - e^{i\varphi J_z}\mathcal{A}_B e^{-i\varphi J_z}\right) \Gamma \; .$$
Let $\hat{\mathcal{A}}_B := i J_z - e^{i\varphi J_z}\mathcal{A}_B e^{-i\varphi J_z}$. A straightforward computation yields
$$\hat{\mathcal{A}}_B \; = \; \frac{i}{2} \begin{pmatrix}
\cos \theta & -\operatorname{sech}\left(\frac{\beta \omega_0}{2} \right) \sin \theta \\
-\operatorname{sech}\left(\frac{\beta \omega_0}{2} \right) \sin \theta & -\cos \theta
\end{pmatrix} \, .
$$
Since the transformed generator $\hat{\mathcal{A}}_B$ is independent of $\varphi$ and $\Gamma(\theta, 0) = \one$, the solution is simply
$$ \Gamma(\theta, 2\pi) \; = \; e^{2\pi \hat{\mathcal{A}}_B}. $$
Substituting back, we get the lifted Berry holonomy
$$U_B (\theta) \; = \; - e^{2\pi \hat{\mathcal{A}}_B} \; .$$ 

\noindent The spectrum of $U_B(\theta)$ can thus be determined from the eigenvalues of $\hat{\mathcal{A}}_B$. These eigenvalues are given by
$$
%(\sigma_B)_\pm \; = \; 
\pm \frac{i}{2} \sqrt{1 - \operatorname{tanh}^2\left(\frac{\beta \omega_0}{2}\right) \sin^2\theta}.$$
Consequently, the eigenvalues of the lifted Berry holonomy $U_B$, $(h_B)_\pm$, associated with the path $\rho_\beta(\theta, \varphi)$ can be written as $(h_B)_\pm = e^{2\pi i \mu_\pm}$, where
\begin{equation}\label{eq: eigenvalues holonomy spin 1-2}
\mu_\pm \; = \frac{1}{2}\left(1 \pm \sqrt{1 - \operatorname{tanh}^2\left(\frac{\beta \omega_0}{2}\right) \sin^2\theta}\,\right).
\end{equation}
Notice that, in this case, the spectrum of the Berry holonomy coincides with that obtained from the Uhlmann connection~\cite{Dabrowski1990,Hou2021}. 

\begin{figure}[!htb]%{0.5\textwidth}
      %\hspace*{0.1cm}
  \begin{overpic}[width=1.0\columnwidth]{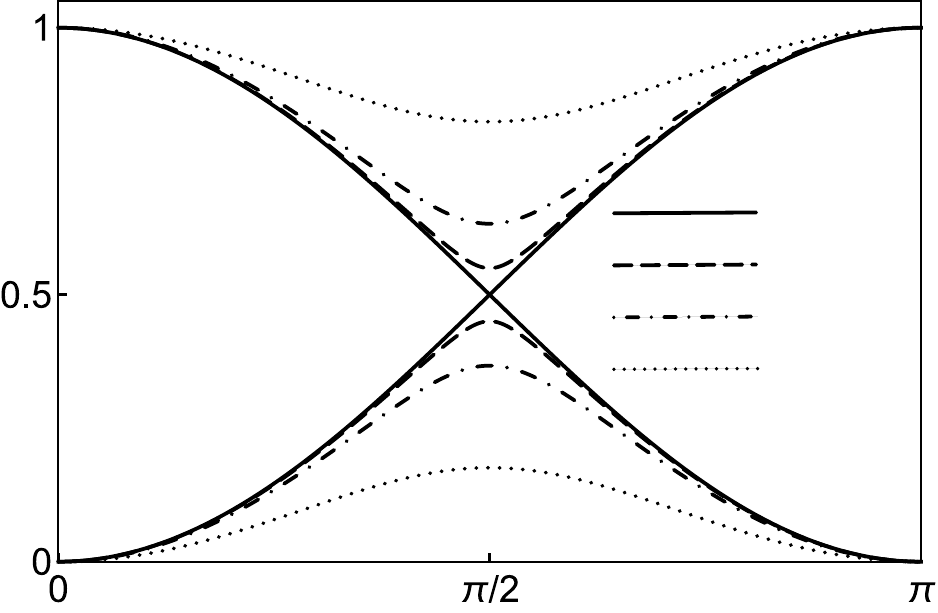}
  % \begin{overpic}[width=\linewidth,grid]{fig-3-9b-print.pdf}
    % Las coordenadas van de 0 a 100 (porcentaje del ancho/alto)
    \put(82, 25){\mbox{\scriptsize $\beta\omega_0\!=\!2$}}
     \put(82, 30.7){\mbox{\scriptsize $\beta\omega_0\!=\!4$}}
      \put(82, 36){\mbox{\scriptsize $\beta\omega_0\!=\!6$} }
     \put(82, 42){\mbox{\scriptsize $\beta\omega_0\!=\!\infty$}}
  \end{overpic}
  \caption{\footnotesize Normalized eigenphases $\mu_\pm$ of the lifted Berry holonomy as functions of the polar angle $\theta$ for the spin-$1/2$ Gibbs states of Eq.~\eqref{eq: density matrix spin-j}. Dotted, dash-dotted, and
dashed curves correspond to $\beta\omega_0=2$, $4$, and $6$,
respectively. The solid curves show the zero-temperature limit
($\beta\omega_0\!\to\!\infty$). For this family of states, the lifted Berry
and Uhlmann holonomies have identical eigenphases.}
  \label{fig:spin-one-half}
  \end{figure}

In figure \ref{fig:spin-one-half} we plot the eigenphases $\mu_+$ and $\mu_-$ as functions of the angle $\theta$ for different values of $\beta \omega_0$. Of particular interest is the zero-temperature limit $(\beta\!\to\!\infty)$, in which, for nonzero $\omega_0$, the eigenphases of the lifted Berry holonomy reduce to
$$\lim_{\beta \to \infty} \mu_\pm \; = \; \frac{1}{2}(1 \pm |\cos \theta |) \; .$$
Thus, the spectrum of the lifted Berry holonomy, in this limit, corresponds to $\{e^{i \gamma_+}, e^{i \gamma_-}\}$, where $\gamma_\pm$ are precisely the phases obtained in Eq.\eqref{eq:gamma_pm} for the same closed path in the parameter space of the Hamiltonian. Thus, in the zero-temperature limit, as the Gibbs state approaches the projection onto the ground state of the Hamiltonian, the spectrum of the lifted Berry holonomy recovers the two usual Berry factors.

\subsubsection*{Spin j = 1}
Following the same procedure as in the spin-$1/2$ case, we now compute the lifted Berry holonomy associated with the path $\rho_\beta(\theta,\varphi)$ in Eq. \eqref{eq: density matrix spin-j} for $j = 1$ and fixed $\theta$, and determine its spectrum. In this case, the angular momentum operators are given by
$$
\begin{gathered}
J_x=\frac{1}{\sqrt{2}}
\begin{pmatrix}
0 & 1 & 0\\
1 & 0 & 1\\
0 & 1 & 0
\end{pmatrix},
\\[10pt]
J_y=\frac{1}{\sqrt{2}}
\begin{pmatrix}
0 & -i & 0\\
i & 0 & -i\\
0 & i & 0
\end{pmatrix},
\qquad
J_z=
\begin{pmatrix}
1 & 0 & 0\\
0 & 0 & 0\\
0 & 0 & -1
\end{pmatrix}.
\end{gathered}
$$

The unitary matrix $V_1(\theta, \varphi)$ defined in Eq.~\eqref{eq: Eigenvectors integer spin} takes the explicit form:
{\small \begin{equation}\label{eq: matrix V j 1}
	V_1  =  \begin{pmatrix}
	\frac{e^{-i \varphi}}{2}(1 + \cos\theta) & \frac{-1}{\sqrt{2}}e^{-i \varphi} \sin\theta & e^{-i \varphi} \sin^2\frac{\theta}{2} \\
	\frac{1}{\sqrt{2}}\sin\theta & \cos\theta & \frac{-1}{\sqrt{2}}\sin\theta \\
	e^{i \varphi} \sin^2\frac{\theta}{2} & \frac{1}{\sqrt{2}}e^{i \varphi} \sin\theta & \frac{e^{i \varphi}}{2}(1 + \cos\theta)
	\end{pmatrix}.
\end{equation}}
The eigenvalues of the corresponding density matrix $\rho_\beta(\theta,\varphi)$ are
\begin{align*}
	\lambda_1 \; &= \; \frac{e^{-\beta \omega_0}}{1 + e^{-\beta \omega_0} + e^{\beta \omega_0}}, \\
	\lambda_2 \; &= \; \frac{1}{1 + e^{-\beta \omega_0} + e^{\beta \omega_0}}, \\
	\lambda_3 \; &= \; \frac{e^{\beta \omega_0}}{1 + e^{-\beta \omega_0} + e^{\beta \omega_0}}.
\end{align*}
From the explicit form for $V_1(\theta, \varphi)$ in Eq.~\eqref{eq: matrix V j 1}, we obtain
\begin{equation*}\label{eq: V dagger and V differentiated j 1}
	V_1(\theta, \varphi)^\dagger \dot{V}_1(\theta, \varphi) = i \begin{pmatrix}
	-\cos\theta & \frac{\sin\theta}{\sqrt{2}} & 0 \\
	\frac{\sin\theta}{\sqrt{2}} & 0 & \frac{\sin\theta}{\sqrt{2}} \\
	0 & \frac{\sin\theta}{\sqrt{2}} & \cos\theta
	\end{pmatrix},
\end{equation*}
where, as before, the dot denotes differentiation with respect to $\varphi$. Combining this identity and Eq.~\eqref{eq:lifted-Berry-intermediate}, it follows that the connection one-form $\mathcal{A}_B$ related to the path $\rho_\beta(\theta, \varphi)$ is given by
\begin{equation}\label{eq: connection spin j 1}
	\mathcal{A}_B = i \begin{pmatrix}
	-\cos\theta &  \frac{g_+}{\sqrt{2}} \sin\theta & 0 \\
	 \frac{g_+}{\sqrt{2}}\sin\theta & 0 &  \frac{g_-}{\sqrt{2}}\sin\theta \\
	0 & \frac{g_-}{\sqrt{2}} \sin\theta & \cos(\theta)
	\end{pmatrix},
\end{equation}
where
$$g_+ = \sqrt{\lambda_1 \lambda_2} + \sqrt{(1 - \lambda_1) (1 - \lambda_2)},$$
and
$$g_- = \sqrt{\lambda_2 \lambda_3} + \sqrt{(1 - \lambda_2) (1 - \lambda_3)}.$$
Unlike in the spin-$1/2$ case, the connection matrix $\mathcal{A}_B$ is already independent of $\varphi$. The parallel transport equation can therefore be solved directly, yielding the lifted Berry holonomy
$$U_B = e^{-2 \pi \mathcal{A}_B}.$$

To determine its spectrum, it suffices to compute the eigenvalues of $\mathcal{A}_B$ in Eq.\eqref{eq: connection spin j 1}. These are of the form $i \mu_k$, so that the corresponding eigenvalues of $U_B$ are given by $(h_B)_k = e^{-2 \pi i \mu_k}$, where $\mu_k$ is a root of the polynomial
\begin{align}
p(\mu) = \mu^3 &- \left(\cos^2\!\theta + \frac{1}{2}\sin^2\!\theta\,(g_+^2 + g_-^2)\right) \mu \\
&- \frac{1}{2}\cos\theta\sin^2\!\theta\,(g_-^2 - g_+^2).\nonumber
\end{align}
Setting
\begin{align}
\eta &:= \cos^2\!\theta + \frac{1}{2}\sin^2\!\theta\,(g_+^2 + g_-^2),\\
\chi &:= \frac{1}{2}\cos\theta\sin^2\!\theta\,(g_-^2 - g_+^2),
\end{align}
we obtain, for the roots $(k=0,1,2)$,
\begin{equation}
\mu_k = 2\sqrt{\frac{\eta}{3}} \cos\left(\frac{1}{3} \arccos\left(\frac{3\sqrt{3}\chi}{2\eta^{3/2}}\right) + \frac{2 \pi}{3}k\right).
\end{equation}
In the zero-temperature limit $\beta\!\to\!\infty$, the roots simplify to
\begin{equation}
\label{eq:Galois}
\left\{\cos\theta, \; \frac{1}{4}\left(-2 \cos\theta \pm \sqrt{6 - 2\cos 2\theta}\right)\right\}.  
\end{equation}

  \begin{figure}[!htb]%{0.5\textwidth}
      %\hspace*{0.1cm}
  \begin{overpic}[width=1.0\columnwidth]{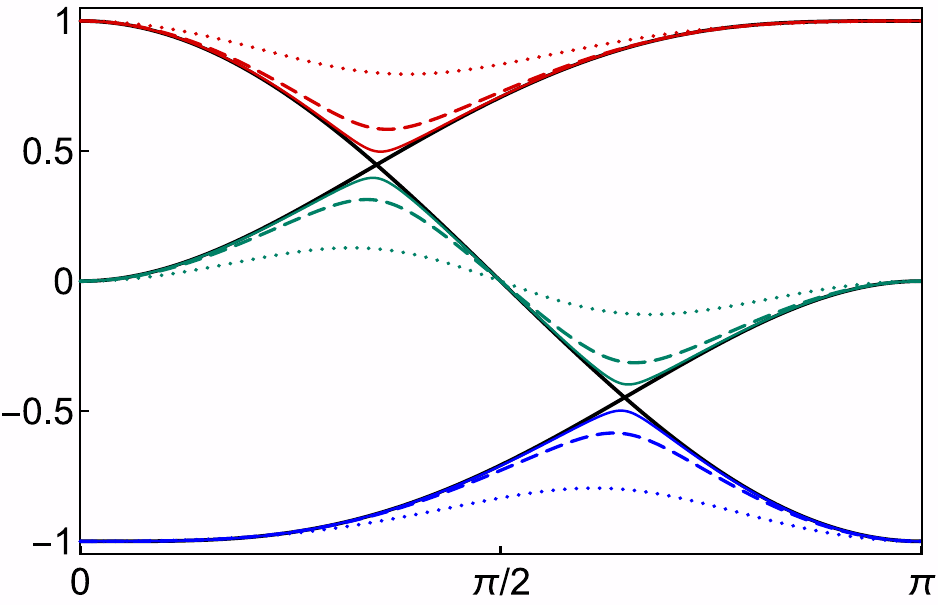}
  \end{overpic}
  \caption{\footnotesize Normalized eigenphases of the lifted Berry holonomy as functions of the polar angle $\theta$ for the spin-1 Gibbs states of Eq.~\eqref{eq: density matrix spin-j}. Red, blue and green  denote    $\mu_0, \mu_1$ and $\mu_2$, respectively. For each color, dotted, dashed and solid lines correspond to  $\beta\omega_0=2,4$, and $6$, respectively. The solid black curves correspond to the three
  analytic branches given by Eq.~\eqref{eq:Galois} 
 in the zero-temperature limit. 
}
  \label{fig:fig2}
  \end{figure}

  \begin{figure}[!htb]%{0.5\textwidth}
      %\hspace*{0.1cm}
  \begin{overpic}[width=1.0\columnwidth]{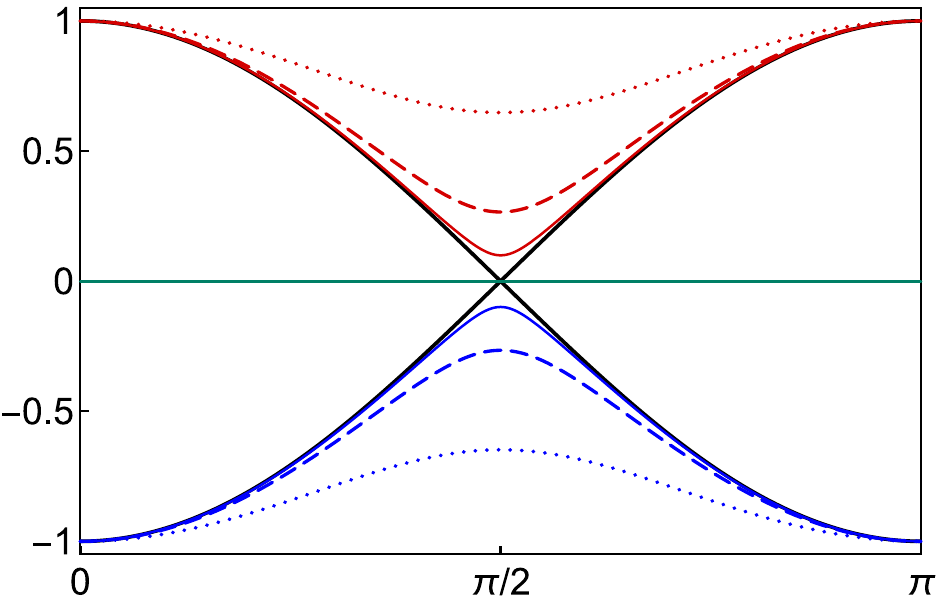}
  \end{overpic}
  \caption{\footnotesize Normalized eigenphases of the Uhlmann holonomy as functions of the polar angle $\theta$ for the spin-1 Gibbs states of Eq.~\eqref{eq: density matrix spin-j}. Colors and line styles follow the conventions of Fig. \ref{fig:fig2}. The green branch, $\mu_2$, is identically zero at all temperatures.
}
  \label{fig:fig3}
  \end{figure}
For the spin-$1/2$ Gibbs-state loops considered here, the lifted Berry and Uhlmann holonomies have identical spectra. For spin $1$, the normalized eigenphases exhibit different crossing patterns in the zero-temperature limit. In Fig.~\ref{fig:fig2}, the gap between $\mu_0$ and $\mu_2$ closes at $\theta_*=\arccos(1/\sqrt{5})$, where both branches take the value $1/\sqrt{5}$. The gap between $\mu_1$ and $\mu_2$ closes at $\pi-\theta_*$, where both branches take the value $-1/\sqrt{5}$. For the Uhlmann holonomy (Fig.~\ref{fig:fig3}), all three normalized eigenphases vanish at $\theta=\pi/2$. This gauge-invariant distinction shows that Berry parallel transport of the lifted projectors and Uhlmann parallel transport can assign inequivalent holonomies to the same closed path of density matrices. The two constructions thus give distinct geometric extensions of the Berry phase to mixed states.
\section{Conclusions}\label{sec:conclusions}
In this work, we have introduced a new approach to geometric phases for mixed states within the same framework as the usual Berry phase for pure states. Our construction is based on associating an orthogonal projection with each density matrix and studying the corresponding Berry holonomy.

In Section~\ref{sec:geom-phases}, we revisited the Berry phase by examining its relation to Kato's transport equation, both in the nondegenerate and degenerate cases. Although this relation arises naturally in the context of the \emph{Adiabatic theorem}, geometric phases can be understood independently of adiabatic evolution, purely in terms of the geometry of families of spectral projections. Motivated by this observation, and inspired by the work of Corach, Porta and Recht~\cite{Corach1990}, we introduced a principal bundle whose base space consists of orthogonal projections of fixed rank and constructed a canonical connection on this bundle. We then showed that Kato's transport equation describes precisely the parallel transport associated with this connection, providing a geometric interpretation of the Berry phase and its non-Abelian generalization in terms of holonomy.

Another important motivation for our approach comes from Araki's doubled-space representation of quasifree states~\cite{Araki1971}. As briefly noted in Section~\ref{Sub: from density matrices to projections}, our construction is closely related to this representation, although our purpose here is geometric. Building on the framework developed in Section~\ref{sec:geom-phases}, we introduced in Section~\ref{Section: Lifted Berry Phase} a construction that associates with every density matrix $\rho \in M_n(\mathbb{C})$ a rank-$n$ projection in $M_{2n}(\mathbb{C})$, regardless of whether $\rho$ is invertible. In this way, paths of density matrices give rise to paths of projections to which the Berry--Kato parallel transport can be applied.

An important feature of our construction is that it allows us to treat density matrices of different ranks within the same geometric framework. This is particularly relevant when considering the zero-temperature limit of families of Gibbs states. As discussed in Sec.~\ref{Sub: from density matrices to projections}, if these states are associated with a closed path of Hamiltonians whose ground state is nondegenerate and separated from the rest of the spectrum by a gap along the entire path, the holonomy associated with the limiting path of projections contains, as one of its eigenvalues, the usual Berry factor associated with the path of ground states. The important point here is that both the finite-temperature holonomies and the holonomy associated with the limiting path are described by the same connection on the same principal bundle, despite the change in rank of the density matrices. This should be contrasted with Uhlmann's formulation, where the stratification of the space of density matrices according to their ranks introduces additional difficulties, particularly when considering the zero-temperature limit.

In Sec.~\ref{Sub: Examples}, we illustrated our construction by considering the coupling of a spin to an external magnetic field. For spin $j = 1/2$, we found that the spectra of the lifted Berry and Uhlmann holonomies coincide for all temperatures. The spin $j=1$ example shows, however, that this agreement does not hold in general. Our construction thus gives rise to a notion of geometric phase for mixed states that, while sharing some features with the Uhlmann phase, is formulated entirely within the geometric framework underlying the Berry phase. We emphasize that the comparison between the two approaches has been carried out at the level of the spectra of the corresponding holonomy matrices.

The agreement found in the spin-$1/2$ example motivates the study of the relation between the two holonomies in more general two-level systems, particularly for paths of normalized Gibbs states of two-band Bloch or Bogoliubov–de Gennes Hamiltonians. The spin-$1$ example establishes, however, that three levels already suffice for the two holonomies to have different spectra along the same loop. This identifies multiband systems as a natural setting in which to investigate how symmetries constrain the spectral differences between the two holonomies.

The connection with Araki's representation also suggests a possible direction for future research concerning fermionic systems in the thermodynamic limit. A natural question in this context is whether the geometric framework developed here can be related to the $\mathbb{Z}_2$-index for quasifree fermions studied in~\cite{Calderon-Garcia2017,Aza2022} and, more generally, whether it can provide a geometric description of such topological indices at nonzero temperatures without relying on translation invariance.

From an experimental point of view, the measurement of non-Abelian Berry holonomies~\cite{Li2016, Sugawa2021} opens up another direction of research. In view of the geometric nature of our construction, it would be interesting to investigate whether existing experimental protocols for the measurement of non-Abelian geometric phases can be adapted to the lifted Berry phase.

Finally, our construction is not restricted to density matrices or finite-dimensional systems. In fact, it admits a direct extension to unital $C^*$-algebras. Using the same construction as in Subsection~\ref{Sub: from density matrices to projections}, given a continuous path of positive contractions in a unital $C^*$-algebra $\mathscr{A}$, we can construct a corresponding path of projections in $M_2(\mathscr{A})$. Whenever the lifted path is sufficiently regular, its Berry holonomy can be studied within the same geometric framework. 

\section*{Acknowledgements}
J. G\'omez acknowledges financial support from the Faculty of Sciences of Universidad de los Andes through project No. INV-2026-230-3641.
 A. F. Reyes-Lega and J. G\'omez acknowledge financial support from the Vice Presidency of Research and Creation at Universidad de los Andes (Project No. INV-2025-220-3480). The authors  would also like to thank L\'azaro Recht for numerous stimulating and insightful discussions related to this work.


\begin{thebibliography}{37}%
\makeatletter
\providecommand \@ifxundefined [1]{%
 \@ifx{#1\undefined}
}%
\providecommand \@ifnum [1]{%
 \ifnum #1\expandafter \@firstoftwo
 \else \expandafter \@secondoftwo
 \fi
}%
\providecommand \@ifx [1]{%
 \ifx #1\expandafter \@firstoftwo
 \else \expandafter \@secondoftwo
 \fi
}%
\providecommand \natexlab [1]{#1}%
\providecommand \enquote  [1]{``#1''}%
\providecommand \bibnamefont  [1]{#1}%
\providecommand \bibfnamefont [1]{#1}%
\providecommand \citenamefont [1]{#1}%
\providecommand \href@noop [0]{\@secondoftwo}%
\providecommand \href [0]{\begingroup \@sanitize@url \@href}%
\providecommand \@href[1]{\@@startlink{#1}\@@href}%
\providecommand \@@href[1]{\endgroup#1\@@endlink}%
\providecommand \@sanitize@url [0]{\catcode `\\12\catcode `\$12\catcode
  `\&12\catcode `\#12\catcode `\^12\catcode `\_12\catcode `\%12\relax}%
\providecommand \@@startlink[1]{}%
\providecommand \@@endlink[0]{}%
\providecommand \url  [0]{\begingroup\@sanitize@url \@url }%
\providecommand \@url [1]{\endgroup\@href {#1}{\urlprefix }}%
\providecommand \urlprefix  [0]{URL }%
\providecommand \Eprint [0]{\href }%
\providecommand \doibase [0]{https://doi.org/}%
\providecommand \selectlanguage [0]{\@gobble}%
\providecommand \bibinfo  [0]{\@secondoftwo}%
\providecommand \bibfield  [0]{\@secondoftwo}%
\providecommand \translation [1]{[#1]}%
\providecommand \BibitemOpen [0]{}%
\providecommand \bibitemStop [0]{}%
\providecommand \bibitemNoStop [0]{.\EOS\space}%
\providecommand \EOS [0]{\spacefactor3000\relax}%
\providecommand \BibitemShut  [1]{\csname bibitem#1\endcsname}%
\let\auto@bib@innerbib\@empty
%</preamble>
\bibitem [{\citenamefont {Bohm}\ \emph {et~al.}(2003)\citenamefont {Bohm},
  \citenamefont {Mostafazadeh}, \citenamefont {Koizumi}, \citenamefont {Niu},\
  and\ \citenamefont {Zwanziger}}]{Bohm2003}%
  \BibitemOpen
  \bibfield  {author} {\bibinfo {author} {\bibfnamefont {A.}~\bibnamefont
  {Bohm}}, \bibinfo {author} {\bibfnamefont {A.}~\bibnamefont {Mostafazadeh}},
  \bibinfo {author} {\bibfnamefont {H.}~\bibnamefont {Koizumi}}, \bibinfo
  {author} {\bibfnamefont {Q.}~\bibnamefont {Niu}},\ and\ \bibinfo {author}
  {\bibfnamefont {J.}~\bibnamefont {Zwanziger}},\ }\href
  {https://doi.org/10.1007/978-3-662-10333-3} {\emph {\bibinfo {title} {The
  {G}eometric {P}hase in {Q}uantum {S}ystems}}},\ Theoretical and
  {M}athematical {P}hysics\ (\bibinfo  {publisher} {Springer Berlin,
  Heidelberg},\ \bibinfo {year} {2003})\BibitemShut {NoStop}%
\bibitem [{\citenamefont {Cohen}\ \emph {et~al.}(2019)\citenamefont {Cohen},
  \citenamefont {Larocque}, \citenamefont {Bouchard}, \citenamefont
  {Nejadsattari}, \citenamefont {Gefen},\ and\ \citenamefont
  {Karimi}}]{Cohen2019}%
  \BibitemOpen
  \bibfield  {author} {\bibinfo {author} {\bibfnamefont {E.}~\bibnamefont
  {Cohen}}, \bibinfo {author} {\bibfnamefont {H.}~\bibnamefont {Larocque}},
  \bibinfo {author} {\bibfnamefont {F.}~\bibnamefont {Bouchard}}, \bibinfo
  {author} {\bibfnamefont {F.}~\bibnamefont {Nejadsattari}}, \bibinfo {author}
  {\bibfnamefont {Y.}~\bibnamefont {Gefen}},\ and\ \bibinfo {author}
  {\bibfnamefont {E.}~\bibnamefont {Karimi}},\ }\bibfield  {title} {\bibinfo
  {title} {Geometric phase from {A}haronov-{B}ohm to {P}ancharatnam-{B}erry and
  beyond},\ }\href {https://doi.org/10.1038/s42254-019-0071-1} {\bibfield
  {journal} {\bibinfo  {journal} {Nature Reviews Physics}\ }\textbf {\bibinfo
  {volume} {1}},\ \bibinfo {pages} {437} (\bibinfo {year} {2019})}\BibitemShut
  {NoStop}%
\bibitem [{\citenamefont {Berry}(1984)}]{Berry1984}%
  \BibitemOpen
  \bibfield  {author} {\bibinfo {author} {\bibfnamefont {M.~V.}\ \bibnamefont
  {Berry}},\ }\bibfield  {title} {\bibinfo {title} {Quantal phase factors
  accompanying adiabatic changes},\ }\href
  {https://doi.org/10.1098/rspa.1984.0023} {\bibfield  {journal} {\bibinfo
  {journal} {Proc. R. Soc. London A}\ }\textbf {\bibinfo {volume} {392}},\
  \bibinfo {pages} {45} (\bibinfo {year} {1984})}\BibitemShut {NoStop}%
\bibitem [{\citenamefont {Simon}(1983)}]{Simon1983}%
  \BibitemOpen
  \bibfield  {author} {\bibinfo {author} {\bibfnamefont {B.}~\bibnamefont
  {Simon}},\ }\bibfield  {title} {\bibinfo {title} {Holonomy, the {Q}uantum
  {A}diabatic {T}heorem, and {B}erry's {P}hase},\ }\href
  {https://doi.org/10.1103/PhysRevLett.51.2167} {\bibfield  {journal} {\bibinfo
   {journal} {Phys. Rev. Lett.}\ }\textbf {\bibinfo {volume} {51}},\ \bibinfo
  {pages} {2167} (\bibinfo {year} {1983})}\BibitemShut {NoStop}%
\bibitem [{\citenamefont {Kohmoto}(1985)}]{Kohmoto1985}%
  \BibitemOpen
  \bibfield  {author} {\bibinfo {author} {\bibfnamefont {M.}~\bibnamefont
  {Kohmoto}},\ }\bibfield  {title} {\bibinfo {title} {Topological invariant and
  the quantization of the {H}all conductance},\ }\href
  {https://doi.org/https://doi.org/10.1016/0003-4916(85)90148-4} {\bibfield
  {journal} {\bibinfo  {journal} {Annals of Physics}\ }\textbf {\bibinfo
  {volume} {160}},\ \bibinfo {pages} {343} (\bibinfo {year}
  {1985})}\BibitemShut {NoStop}%
\bibitem [{\citenamefont {Thouless}\ \emph {et~al.}(1982)\citenamefont
  {Thouless}, \citenamefont {Kohmoto}, \citenamefont {Nightingale},\ and\
  \citenamefont {den Nijs}}]{Thouless1982}%
  \BibitemOpen
  \bibfield  {author} {\bibinfo {author} {\bibfnamefont {D.~J.}\ \bibnamefont
  {Thouless}}, \bibinfo {author} {\bibfnamefont {M.}~\bibnamefont {Kohmoto}},
  \bibinfo {author} {\bibfnamefont {M.~P.}\ \bibnamefont {Nightingale}},\ and\
  \bibinfo {author} {\bibfnamefont {M.}~\bibnamefont {den Nijs}},\ }\bibfield
  {title} {\bibinfo {title} {Quantized {H}all {C}onductance in a
  {T}wo-{D}imensional {P}eriodic {P}otential},\ }\href
  {https://doi.org/10.1103/PhysRevLett.49.405} {\bibfield  {journal} {\bibinfo
  {journal} {Phys. Rev. Lett.}\ }\textbf {\bibinfo {volume} {49}},\ \bibinfo
  {pages} {405} (\bibinfo {year} {1982})}\BibitemShut {NoStop}%
\bibitem [{\citenamefont {Hasan}\ and\ \citenamefont
  {Kane}(2010)}]{Hasan2010a}%
  \BibitemOpen
  \bibfield  {author} {\bibinfo {author} {\bibfnamefont {M.~Z.}\ \bibnamefont
  {Hasan}}\ and\ \bibinfo {author} {\bibfnamefont {C.~L.}\ \bibnamefont
  {Kane}},\ }\bibfield  {title} {\bibinfo {title} {Colloquium: Topological
  {I}nsulators},\ }\href {https://doi.org/10.1103/RevModPhys.82.3045}
  {\bibfield  {journal} {\bibinfo  {journal} {Rev. Mod. Phys.}\ }\textbf
  {\bibinfo {volume} {82}},\ \bibinfo {pages} {3045} (\bibinfo {year}
  {2010})}\BibitemShut {NoStop}%
\bibitem [{\citenamefont {Altland}\ and\ \citenamefont
  {Zirnbauer}(1997)}]{Altland1997}%
  \BibitemOpen
  \bibfield  {author} {\bibinfo {author} {\bibfnamefont {A.}~\bibnamefont
  {Altland}}\ and\ \bibinfo {author} {\bibfnamefont {M.~R.}\ \bibnamefont
  {Zirnbauer}},\ }\bibfield  {title} {\bibinfo {title} {Nonstandard symmetry
  classes in mesoscopic normal-superconducting hybrid structures},\ }\href
  {https://doi.org/10.1103/PhysRevB.55.1142} {\bibfield  {journal} {\bibinfo
  {journal} {Phys. Rev. B}\ }\textbf {\bibinfo {volume} {55}},\ \bibinfo
  {pages} {1142} (\bibinfo {year} {1997})}\BibitemShut {NoStop}%
\bibitem [{\citenamefont {Kitaev}(2009)}]{Kitaev2009}%
  \BibitemOpen
  \bibfield  {author} {\bibinfo {author} {\bibfnamefont {A.}~\bibnamefont
  {Kitaev}},\ }\bibfield  {title} {\bibinfo {title} {Periodic table for
  topological insulators and superconductors},\ }\href
  {https://doi.org/10.1063/1.3149495} {\bibfield  {journal} {\bibinfo
  {journal} {AIP Conference Proceedings}\ }\textbf {\bibinfo {volume} {1134}},\
  \bibinfo {pages} {22} (\bibinfo {year} {2009})}\BibitemShut {NoStop}%
\bibitem [{\citenamefont {Ryu}\ \emph {et~al.}(2010)\citenamefont {Ryu},
  \citenamefont {Schnyder}, \citenamefont {Furusaki},\ and\ \citenamefont
  {Ludwig}}]{Ryu2010}%
  \BibitemOpen
  \bibfield  {author} {\bibinfo {author} {\bibfnamefont {S.}~\bibnamefont
  {Ryu}}, \bibinfo {author} {\bibfnamefont {A.~P.}\ \bibnamefont {Schnyder}},
  \bibinfo {author} {\bibfnamefont {A.}~\bibnamefont {Furusaki}},\ and\
  \bibinfo {author} {\bibfnamefont {A.~W.~W.}\ \bibnamefont {Ludwig}},\
  }\bibfield  {title} {\bibinfo {title} {Topological insulators and
  superconductors: tenfold way and dimensional hierarchy},\ }\href
  {https://doi.org/10.1088/1367-2630/12/6/065010} {\bibfield  {journal}
  {\bibinfo  {journal} {New Journal of Physics}\ }\textbf {\bibinfo {volume}
  {12}},\ \bibinfo {pages} {065010} (\bibinfo {year} {2010})}\BibitemShut
  {NoStop}%
\bibitem [{\citenamefont {Stone}\ \emph {et~al.}(2010)\citenamefont {Stone},
  \citenamefont {Chiu},\ and\ \citenamefont {Roy}}]{Stone2010}%
  \BibitemOpen
  \bibfield  {author} {\bibinfo {author} {\bibfnamefont {M.}~\bibnamefont
  {Stone}}, \bibinfo {author} {\bibfnamefont {C.-K.}\ \bibnamefont {Chiu}},\
  and\ \bibinfo {author} {\bibfnamefont {A.}~\bibnamefont {Roy}},\ }\bibfield
  {title} {\bibinfo {title} {Symmetries, dimensions and topological insulators:
  the mechanism behind the face of the {B}ott clock},\ }\href
  {https://doi.org/10.1088/1751-8113/44/4/045001} {\bibfield  {journal}
  {\bibinfo  {journal} {Journal of Physics A: Mathematical and Theoretical}\
  }\textbf {\bibinfo {volume} {44}},\ \bibinfo {pages} {045001} (\bibinfo
  {year} {2010})}\BibitemShut {NoStop}%
\bibitem [{\citenamefont {Qi}\ and\ \citenamefont {Zhang}(2011)}]{Qi2011}%
  \BibitemOpen
  \bibfield  {author} {\bibinfo {author} {\bibfnamefont {X.-L.}\ \bibnamefont
  {Qi}}\ and\ \bibinfo {author} {\bibfnamefont {S.-C.}\ \bibnamefont {Zhang}},\
  }\bibfield  {title} {\bibinfo {title} {Topological insulators and
  superconductors},\ }\href {https://doi.org/10.1103/RevModPhys.83.1057}
  {\bibfield  {journal} {\bibinfo  {journal} {Rev. Mod. Phys.}\ }\textbf
  {\bibinfo {volume} {83}},\ \bibinfo {pages} {1057} (\bibinfo {year}
  {2011})}\BibitemShut {NoStop}%
\bibitem [{\citenamefont {Abramovici}\ and\ \citenamefont
  {Kalugin}(2012)}]{Abramovici2012}%
  \BibitemOpen
  \bibfield  {author} {\bibinfo {author} {\bibfnamefont {G.}~\bibnamefont
  {Abramovici}}\ and\ \bibinfo {author} {\bibfnamefont {P.}~\bibnamefont
  {Kalugin}},\ }\bibfield  {title} {\bibinfo {title} {Clifford {M}odules and
  {S}ymmetries of {T}opological {I}nsulators},\ }\href
  {https://doi.org/10.1142/S0219887812500235} {\bibfield  {journal} {\bibinfo
  {journal} {Int. J. Geom. Methods Mod. Phys.}\ }\textbf {\bibinfo {volume}
  {09}},\ \bibinfo {pages} {1250023} (\bibinfo {year} {2012})}\BibitemShut
  {NoStop}%
\bibitem [{\citenamefont {Thiang}(2016)}]{Thiang2016}%
  \BibitemOpen
  \bibfield  {author} {\bibinfo {author} {\bibfnamefont {G.~C.}\ \bibnamefont
  {Thiang}},\ }\bibfield  {title} {\bibinfo {title} {On the {K}-{T}heoretic
  {C}lassification of {T}opological {P}hases of {M}atter},\ }\href
  {https://doi.org/10.1007/s00023-015-0418-9} {\bibfield  {journal} {\bibinfo
  {journal} {Annales Henri Poincar\'e}\ }\textbf {\bibinfo {volume} {17}},\
  \bibinfo {pages} {757} (\bibinfo {year} {2016})}\BibitemShut {NoStop}%
\bibitem [{\citenamefont {Cornfeld}\ and\ \citenamefont
  {Carmeli}(2021)}]{Cornfeld2021}%
  \BibitemOpen
  \bibfield  {author} {\bibinfo {author} {\bibfnamefont {E.}~\bibnamefont
  {Cornfeld}}\ and\ \bibinfo {author} {\bibfnamefont {S.}~\bibnamefont
  {Carmeli}},\ }\bibfield  {title} {\bibinfo {title} {Tenfold topology of
  crystals: Unified classification of crystalline topological insulators and
  superconductors},\ }\href {https://doi.org/10.1103/PhysRevResearch.3.013052}
  {\bibfield  {journal} {\bibinfo  {journal} {Phys. Rev. Res.}\ }\textbf
  {\bibinfo {volume} {3}},\ \bibinfo {pages} {013052} (\bibinfo {year}
  {2021})}\BibitemShut {NoStop}%
\bibitem [{\citenamefont {Luo}\ and\ \citenamefont {Wu}(2025)}]{Luo2025}%
  \BibitemOpen
  \bibfield  {author} {\bibinfo {author} {\bibfnamefont {X.-J.}\ \bibnamefont
  {Luo}}\ and\ \bibinfo {author} {\bibfnamefont {F.}~\bibnamefont {Wu}},\
  }\bibfield  {title} {\bibinfo {title} {Boundary topological insulators and
  superconductors of {A}ltland-{Z}irnbauer tenfold classes},\ }\href
  {https://doi.org/10.1103/xfkg-drhb} {\bibfield  {journal} {\bibinfo
  {journal} {Phys. Rev. B}\ }\textbf {\bibinfo {volume} {111}},\ \bibinfo
  {pages} {245143} (\bibinfo {year} {2025})}\BibitemShut {NoStop}%
\bibitem [{\citenamefont {Viyuela}\ \emph {et~al.}(2014)\citenamefont
  {Viyuela}, \citenamefont {Rivas},\ and\ \citenamefont
  {Martin-Delgado}}]{Viyuela2014}%
  \BibitemOpen
  \bibfield  {author} {\bibinfo {author} {\bibfnamefont {O.}~\bibnamefont
  {Viyuela}}, \bibinfo {author} {\bibfnamefont {A.}~\bibnamefont {Rivas}},\
  and\ \bibinfo {author} {\bibfnamefont {M.~A.}\ \bibnamefont
  {Martin-Delgado}},\ }\bibfield  {title} {\bibinfo {title} {Uhlmann {P}hase as
  a {T}opological {M}easure for {O}ne-{D}imensional {F}ermion {S}ystems},\
  }\href {https://doi.org/10.1103/PhysRevLett.112.130401} {\bibfield  {journal}
  {\bibinfo  {journal} {Phys. Rev. Lett.}\ }\textbf {\bibinfo {volume} {112}},\
  \bibinfo {pages} {130401} (\bibinfo {year} {2014})}\BibitemShut {NoStop}%
\bibitem [{\citenamefont {Kawabata}\ \emph {et~al.}(2019)\citenamefont
  {Kawabata}, \citenamefont {Shiozaki}, \citenamefont {Ueda},\ and\
  \citenamefont {Sato}}]{Kawabata2019}%
  \BibitemOpen
  \bibfield  {author} {\bibinfo {author} {\bibfnamefont {K.}~\bibnamefont
  {Kawabata}}, \bibinfo {author} {\bibfnamefont {K.}~\bibnamefont {Shiozaki}},
  \bibinfo {author} {\bibfnamefont {M.}~\bibnamefont {Ueda}},\ and\ \bibinfo
  {author} {\bibfnamefont {M.}~\bibnamefont {Sato}},\ }\bibfield  {title}
  {\bibinfo {title} {Symmetry and {T}opology in {N}on-{H}ermitian {P}hysics},\
  }\href {https://doi.org/10.1103/PhysRevX.9.041015} {\bibfield  {journal}
  {\bibinfo  {journal} {Phys. Rev. X}\ }\textbf {\bibinfo {volume} {9}},\
  \bibinfo {pages} {041015} (\bibinfo {year} {2019})}\BibitemShut {NoStop}%
\bibitem [{\citenamefont {Uhlmann}(1986)}]{Uhlmann1986}%
  \BibitemOpen
  \bibfield  {author} {\bibinfo {author} {\bibfnamefont {A.}~\bibnamefont
  {Uhlmann}},\ }\bibfield  {title} {\bibinfo {title} {Parallel transport and
  ``quantum holonomy'' along density operators},\ }\href
  {https://doi.org/https://doi.org/10.1016/0034-4877(86)90055-8} {\bibfield
  {journal} {\bibinfo  {journal} {Reports on Mathematical Physics}\ }\textbf
  {\bibinfo {volume} {24}},\ \bibinfo {pages} {229} (\bibinfo {year}
  {1986})}\BibitemShut {NoStop}%
\bibitem [{\citenamefont {Dabrowski}\ and\ \citenamefont
  {Jadczyk}(1989)}]{Dabrowski1989}%
  \BibitemOpen
  \bibfield  {author} {\bibinfo {author} {\bibfnamefont {L.}~\bibnamefont
  {Dabrowski}}\ and\ \bibinfo {author} {\bibfnamefont {A.}~\bibnamefont
  {Jadczyk}},\ }\bibfield  {title} {\bibinfo {title} {Quantum statistical
  holonomy},\ }\href {https://doi.org/10.1088/0305-4470/22/15/032} {\bibfield
  {journal} {\bibinfo  {journal} {Journal of Physics A: Mathematical and
  General}\ }\textbf {\bibinfo {volume} {22}},\ \bibinfo {pages} {3167}
  (\bibinfo {year} {1989})}\BibitemShut {NoStop}%
\bibitem [{\citenamefont {Dabrowski}\ and\ \citenamefont
  {Grosse}(1990)}]{Dabrowski1990}%
  \BibitemOpen
  \bibfield  {author} {\bibinfo {author} {\bibfnamefont {L.}~\bibnamefont
  {Dabrowski}}\ and\ \bibinfo {author} {\bibfnamefont {H.}~\bibnamefont
  {Grosse}},\ }\bibfield  {title} {\bibinfo {title} {On quantum holonomy for
  mixed states},\ }\href {https://doi.org/10.1007/BF01039313} {\bibfield
  {journal} {\bibinfo  {journal} {Letters in Mathematical Physics}\ }\textbf
  {\bibinfo {volume} {19}},\ \bibinfo {pages} {205} (\bibinfo {year}
  {1990})}\BibitemShut {NoStop}%
\bibitem [{\citenamefont {Andersson}\ \emph {et~al.}(2016)\citenamefont
  {Andersson}, \citenamefont {Bengtsson}, \citenamefont {Ericsson},\ and\
  \citenamefont {Sj\"oqvist}}]{Andersson2016}%
  \BibitemOpen
  \bibfield  {author} {\bibinfo {author} {\bibfnamefont {O.}~\bibnamefont
  {Andersson}}, \bibinfo {author} {\bibfnamefont {I.}~\bibnamefont
  {Bengtsson}}, \bibinfo {author} {\bibfnamefont {M.}~\bibnamefont
  {Ericsson}},\ and\ \bibinfo {author} {\bibfnamefont {E.}~\bibnamefont
  {Sj\"oqvist}},\ }\bibfield  {title} {\bibinfo {title} {Geometric phases for
  mixed states of the {K}itaev chain},\ }\href
  {https://doi.org/10.1098/rsta.2015.0231} {\bibfield  {journal} {\bibinfo
  {journal} {Philosophical Transactions of the Royal Society A: Mathematical,
  Physical and Engineering Sciences}\ }\textbf {\bibinfo {volume} {374}},\
  \bibinfo {pages} {20150231} (\bibinfo {year} {2016})}\BibitemShut {NoStop}%
\bibitem [{\citenamefont {Bhattacharya}\ and\ \citenamefont
  {Dutta}(2018)}]{Bhattacharya2018}%
  \BibitemOpen
  \bibfield  {author} {\bibinfo {author} {\bibfnamefont {U.}~\bibnamefont
  {Bhattacharya}}\ and\ \bibinfo {author} {\bibfnamefont {A.}~\bibnamefont
  {Dutta}},\ }\bibfield  {title} {\bibinfo {title} {Topological footprints of
  the {K}itaev chain with long-range superconducting pairings at a finite
  temperature},\ }\href {https://doi.org/10.1103/PhysRevB.97.214505} {\bibfield
   {journal} {\bibinfo  {journal} {Phys. Rev. B}\ }\textbf {\bibinfo {volume}
  {97}},\ \bibinfo {pages} {214505} (\bibinfo {year} {2018})}\BibitemShut
  {NoStop}%
\bibitem [{\citenamefont {Hou}\ \emph {et~al.}(2021)\citenamefont {Hou},
  \citenamefont {Guo},\ and\ \citenamefont {Chien}}]{Hou2021}%
  \BibitemOpen
  \bibfield  {author} {\bibinfo {author} {\bibfnamefont {X.-Y.}\ \bibnamefont
  {Hou}}, \bibinfo {author} {\bibfnamefont {H.}~\bibnamefont {Guo}},\ and\
  \bibinfo {author} {\bibfnamefont {C.-C.}\ \bibnamefont {Chien}},\ }\bibfield
  {title} {\bibinfo {title} {Finite-temperature topological phase transitions
  of spin-$j$ systems in {U}hlmann processes: {G}eneral formalism and
  experimental protocols},\ }\href
  {https://doi.org/10.1103/PhysRevA.104.023303} {\bibfield  {journal} {\bibinfo
   {journal} {Phys. Rev. A}\ }\textbf {\bibinfo {volume} {104}},\ \bibinfo
  {pages} {023303} (\bibinfo {year} {2021})}\BibitemShut {NoStop}%
\bibitem [{\citenamefont {Nieto-Guadarrama}\ \emph {et~al.}(2024)\citenamefont
  {Nieto-Guadarrama}, \citenamefont {Rojas}, \citenamefont {Cota},
  \citenamefont {Maytorena}, \citenamefont {Villavicencio},\ and\ \citenamefont
  {Morachis-Galindo}}]{NietoGuadarrama2024}%
  \BibitemOpen
  \bibfield  {author} {\bibinfo {author} {\bibfnamefont {F.}~\bibnamefont
  {Nieto-Guadarrama}}, \bibinfo {author} {\bibfnamefont {F.}~\bibnamefont
  {Rojas}}, \bibinfo {author} {\bibfnamefont {E.}~\bibnamefont {Cota}},
  \bibinfo {author} {\bibfnamefont {J.~A.}\ \bibnamefont {Maytorena}}, \bibinfo
  {author} {\bibfnamefont {J.}~\bibnamefont {Villavicencio}},\ and\ \bibinfo
  {author} {\bibfnamefont {D.}~\bibnamefont {Morachis-Galindo}},\ }\bibfield
  {title} {\bibinfo {title} {Uhlmann phase of a thermal spin-1 system with zero
  field splitting},\ }\href
  {https://doi.org/https://doi.org/10.1016/j.aop.2024.169706} {\bibfield
  {journal} {\bibinfo  {journal} {Ann. Phys.}\ }\textbf {\bibinfo {volume}
  {467}},\ \bibinfo {pages} {169706} (\bibinfo {year} {2024})}\BibitemShut
  {NoStop}%
\bibitem [{\citenamefont {Wang}\ and\ \citenamefont {He}(2024)}]{Wang2024}%
  \BibitemOpen
  \bibfield  {author} {\bibinfo {author} {\bibfnamefont {C.-Y.}\ \bibnamefont
  {Wang}}\ and\ \bibinfo {author} {\bibfnamefont {Y.}~\bibnamefont {He}},\
  }\bibfield  {title} {\bibinfo {title} {Uhlmann phase winding in
  {B}ose-{E}instein condensates at finite temperature},\ }\href
  {https://doi.org/10.1103/PhysRevA.110.043313} {\bibfield  {journal} {\bibinfo
   {journal} {Phys. Rev. A}\ }\textbf {\bibinfo {volume} {110}},\ \bibinfo
  {pages} {043313} (\bibinfo {year} {2024})}\BibitemShut {NoStop}%
\bibitem [{\citenamefont {Li}\ \emph {et~al.}(2016)\citenamefont {Li},
  \citenamefont {Duca}, \citenamefont {Reitter}, \citenamefont {Grusdt},
  \citenamefont {Demler}, \citenamefont {Endres}, \citenamefont
  {Schleier-Smith}, \citenamefont {Bloch},\ and\ \citenamefont
  {Schneider}}]{Li2016}%
  \BibitemOpen
  \bibfield  {author} {\bibinfo {author} {\bibfnamefont {T.}~\bibnamefont
  {Li}}, \bibinfo {author} {\bibfnamefont {L.}~\bibnamefont {Duca}}, \bibinfo
  {author} {\bibfnamefont {M.}~\bibnamefont {Reitter}}, \bibinfo {author}
  {\bibfnamefont {F.}~\bibnamefont {Grusdt}}, \bibinfo {author} {\bibfnamefont
  {E.}~\bibnamefont {Demler}}, \bibinfo {author} {\bibfnamefont
  {M.}~\bibnamefont {Endres}}, \bibinfo {author} {\bibfnamefont
  {M.}~\bibnamefont {Schleier-Smith}}, \bibinfo {author} {\bibfnamefont
  {I.}~\bibnamefont {Bloch}},\ and\ \bibinfo {author} {\bibfnamefont
  {U.}~\bibnamefont {Schneider}},\ }\bibfield  {title} {\bibinfo {title} {Bloch
  state tomography using {W}ilson lines},\ }\href
  {https://doi.org/10.1126/science.aad5812} {\bibfield  {journal} {\bibinfo
  {journal} {Science}\ }\textbf {\bibinfo {volume} {352}},\ \bibinfo {pages}
  {1094} (\bibinfo {year} {2016})}\BibitemShut {NoStop}%
\bibitem [{\citenamefont {Sugawa}\ \emph {et~al.}(2021)\citenamefont {Sugawa},
  \citenamefont {Salces-Carcoba}, \citenamefont {Yue}, \citenamefont {Putra},\
  and\ \citenamefont {Spielman}}]{Sugawa2021}%
  \BibitemOpen
  \bibfield  {author} {\bibinfo {author} {\bibfnamefont {S.}~\bibnamefont
  {Sugawa}}, \bibinfo {author} {\bibfnamefont {F.}~\bibnamefont
  {Salces-Carcoba}}, \bibinfo {author} {\bibfnamefont {Y.}~\bibnamefont {Yue}},
  \bibinfo {author} {\bibfnamefont {A.}~\bibnamefont {Putra}},\ and\ \bibinfo
  {author} {\bibfnamefont {I.~B.}\ \bibnamefont {Spielman}},\ }\bibfield
  {title} {\bibinfo {title} {Wilson loop and {W}ilczek-{Z}ee phase from a
  non-{A}belian gauge field},\ }\href
  {https://doi.org/10.1038/s41534-021-00483-2} {\bibfield  {journal} {\bibinfo
  {journal} {npj Quantum Information}\ }\textbf {\bibinfo {volume} {7}},\
  \bibinfo {pages} {144} (\bibinfo {year} {2021})}\BibitemShut {NoStop}%
\bibitem [{\citenamefont {Kato}(1950)}]{Kato1950}%
  \BibitemOpen
  \bibfield  {author} {\bibinfo {author} {\bibfnamefont {T.}~\bibnamefont
  {Kato}},\ }\bibfield  {title} {\bibinfo {title} {On the adiabatic theorem of
  quantum mechanics},\ }\href {https://doi.org/10.1143/JPSJ.5.435} {\bibfield
  {journal} {\bibinfo  {journal} {Journal of the Physical Society of Japan}\
  }\textbf {\bibinfo {volume} {5}},\ \bibinfo {pages} {435} (\bibinfo {year}
  {1950})}\BibitemShut {NoStop}%
\bibitem [{\citenamefont {Simon}(2019)}]{Simon2019}%
  \BibitemOpen
  \bibfield  {author} {\bibinfo {author} {\bibfnamefont {B.}~\bibnamefont
  {Simon}},\ }\bibfield  {title} {\bibinfo {title} {Tosio {K}ato's work on
  non-relativistic quantum mechanics: part 2},\ }\href
  {https://doi.org/10.1007/s13373-018-0118-0} {\bibfield  {journal} {\bibinfo
  {journal} {Bull. Math. Sci.}\ }\textbf {\bibinfo {volume} {9}},\ \bibinfo
  {pages} {1950005} (\bibinfo {year} {2019})}\BibitemShut {NoStop}%
\bibitem [{\citenamefont {Wilczek}\ and\ \citenamefont
  {Zee}(1984)}]{Wilczek1984}%
  \BibitemOpen
  \bibfield  {author} {\bibinfo {author} {\bibfnamefont {F.}~\bibnamefont
  {Wilczek}}\ and\ \bibinfo {author} {\bibfnamefont {A.}~\bibnamefont {Zee}},\
  }\bibfield  {title} {\bibinfo {title} {Appearance of {G}auge {S}tructure in
  {S}imple {D}ynamical {S}ystems},\ }\href
  {https://doi.org/10.1103/PhysRevLett.52.2111} {\bibfield  {journal} {\bibinfo
   {journal} {Phys. Rev. Lett.}\ }\textbf {\bibinfo {volume} {52}},\ \bibinfo
  {pages} {2111} (\bibinfo {year} {1984})}\BibitemShut {NoStop}%
\bibitem [{\citenamefont {Corach}\ \emph {et~al.}(1990)\citenamefont {Corach},
  \citenamefont {Porta},\ and\ \citenamefont {Recht}}]{Corach1990}%
  \BibitemOpen
  \bibfield  {author} {\bibinfo {author} {\bibfnamefont {G.}~\bibnamefont
  {Corach}}, \bibinfo {author} {\bibfnamefont {H.}~\bibnamefont {Porta}},\ and\
  \bibinfo {author} {\bibfnamefont {L.}~\bibnamefont {Recht}},\ }\bibfield
  {title} {\bibinfo {title} {Differential geometry of systems of projections in
  {B}anach algebras},\ }\href {https://doi.org/10.2140/pjm.1990.143.209}
  {\bibfield  {journal} {\bibinfo  {journal} {Pac. J. Math.}\ }\textbf
  {\bibinfo {volume} {143}},\ \bibinfo {pages} {209} (\bibinfo {year}
  {1990})}\BibitemShut {NoStop}%
\bibitem [{\citenamefont {Nakahara}(1990)}]{Nakahara1990}%
  \BibitemOpen
  \bibfield  {author} {\bibinfo {author} {\bibfnamefont {M.}~\bibnamefont
  {Nakahara}},\ }\href@noop {} {\emph {\bibinfo {title} {Geometry, {T}opology
  and {P}hysics}}},\ edited by\ \bibinfo {editor} {\bibfnamefont {D.~F.}\
  \bibnamefont {Brewer}},\ Graduate Student Series in Physics\ (\bibinfo
  {publisher} {IOP Publishing},\ \bibinfo {year} {1990})\BibitemShut {NoStop}%
\bibitem [{\citenamefont {Powers}\ and\ \citenamefont
  {St{\o}rmer}(1970)}]{Powers1970}%
  \BibitemOpen
  \bibfield  {author} {\bibinfo {author} {\bibfnamefont {R.~T.}\ \bibnamefont
  {Powers}}\ and\ \bibinfo {author} {\bibfnamefont {E.}~\bibnamefont
  {St{\o}rmer}},\ }\bibfield  {title} {\bibinfo {title} {Free states of the
  canonical anticommutation relations},\ }\href
  {https://doi.org/10.1007/BF01645492} {\bibfield  {journal} {\bibinfo
  {journal} {Communications in Mathematical Physics}\ }\textbf {\bibinfo
  {volume} {16}},\ \bibinfo {pages} {1} (\bibinfo {year} {1970})}\BibitemShut
  {NoStop}%
\bibitem [{\citenamefont {Araki}(1971)}]{Araki1971}%
  \BibitemOpen
  \bibfield  {author} {\bibinfo {author} {\bibfnamefont {H.}~\bibnamefont
  {Araki}},\ }\bibfield  {title} {\bibinfo {title} {On quasifree states of {CAR}
  and {B}ogoliubov automorphisms},\ }\href
  {https://doi.org/10.2977/PRIMS/1195193913} {\bibfield  {journal} {\bibinfo
  {journal} {Publications of the Research Institute for Mathematical Sciences}\
  }\textbf {\bibinfo {volume} {6}},\ \bibinfo {pages} {385} (\bibinfo {year}
  {1971})}\BibitemShut {NoStop}%
\bibitem [{\citenamefont {Calder{\'o}n-Garc{\'\i}a}\ and\ \citenamefont
  {Reyes-Lega}(2018)}]{Calderon-Garcia2017}%
  \BibitemOpen
  \bibfield  {author} {\bibinfo {author} {\bibfnamefont {J.~S.}\ \bibnamefont
  {Calder{\'o}n-Garc{\'\i}a}}\ and\ \bibinfo {author} {\bibfnamefont {A.~F.}\
  \bibnamefont {Reyes-Lega}},\ }\bibfield  {title} {\bibinfo {title} {Majorana
  fermions and orthogonal complex structures},\ }\href
  {https://doi.org/10.1142/S0217732318400011} {\bibfield  {journal} {\bibinfo
  {journal} {Modern Physics Letters A}\ }\textbf {\bibinfo {volume} {33}},\
  \bibinfo {pages} {1840001} (\bibinfo {year} {2018})}\BibitemShut {NoStop}%
\bibitem [{\citenamefont {Aza}\ \emph {et~al.}(2022)\citenamefont {Aza},
  \citenamefont {Reyes-Lega},\ and\ \citenamefont {Sequera}}]{Aza2022}%
  \BibitemOpen
  \bibfield  {author} {\bibinfo {author} {\bibfnamefont {N.~J.~B.}\
  \bibnamefont {Aza}}, \bibinfo {author} {\bibfnamefont {A.~F.}\ \bibnamefont
  {Reyes-Lega}},\ and\ \bibinfo {author} {\bibfnamefont {L.~A.~M.}\
  \bibnamefont {Sequera}},\ }\bibfield  {title} {\bibinfo {title} {{A}
  {Z}(2)-{T}opological {I}ndex for {Q}uasi-{F}ree {F}ermions},\ }\href
  {https://doi.org/10.1007/s11040-022-09421-w} {\bibfield  {journal} {\bibinfo
  {journal} {Mathematical Physics, Analysis and Geometry}\ }\textbf {\bibinfo
  {volume} {25}},\ \bibinfo {pages} {1} (\bibinfo {year} {2022})}\BibitemShut
  {NoStop}%
\end{thebibliography}
\end{document}